\documentclass[aps,prb,superscriptaddress,nofootinbib,longbibliography,10pt]{revtex4-2}
\usepackage[utf8]{inputenc}
\usepackage[T1]{fontenc}
\usepackage{graphicx}
\usepackage{amsmath,amssymb,bm}
\usepackage{booktabs}
\usepackage{xcolor}
\usepackage{float}
\usepackage[colorlinks=true,linkcolor=blue,citecolor=blue,urlcolor=blue]{hyperref}

\newcommand{\gchem}{\gamma_{\mathrm{chem}}}
\newcommand{\Fslab}{F_{\mathrm{slab}}}
\newcommand{\figfile}[2][width=\textwidth]{\IfFileExists{#2}{\includegraphics[#1]{#2}}%
  {\fbox{\parbox{0.95\textwidth}{\centering\vspace{1.5cm}figure being redrawn: \texttt{\detokenize{#2}}\vspace{1.5cm}}}}}

\begin{document}

\title{When short-range order decouples partial dislocations}

\author{Yong-Chao Wu}
\email{Corresponding author: yongchao.wu@aalto.fi}
\affiliation{Aalto University, Department of Applied Physics, PO Box 11000, 00076 Aalto, Espoo, Finland}
\author{Tero M\"{a}kinen}
\email{Corresponding author: tero.j.makinen@aalto.fi}
\affiliation{Aalto University, Department of Applied Physics, PO Box 11000, 00076 Aalto, Espoo, Finland}
\author{Amin Esfandiarpour}
\affiliation{NOMATEN Centre of Excellence, National Centre for Nuclear Research, A. Soltana 7 St., 05-400 Otwock, Poland}
\author{Mikko Alava}
\affiliation{Aalto University, Department of Applied Physics, PO Box 11000, 00076 Aalto, Espoo, Finland}

\date{\today}

\begin{abstract}
Chemical short-range order (SRO) strengthens concentrated alloys,
with Fisher's classical estimate, $\gchem/b$, treating a dislocation
as a single line that shears the order at an energy cost $\gchem$ per unit area.
In a dissociated dislocation, however, this cost is partitioned between
the leading ($\gamma$) and trailing ($\gchem-\gamma$) partials,
where $\gamma$ is the stacking-fault energy.
Using machine-learned molecular dynamics with up to 27 million atoms,
we show that a simple energetic criterion governs partial dislocation
motion in Cr--Co--Ni alloys.
When $\gchem>2\gamma$, as in equiatomic CrCoNi, the leading partial escapes,
leaving the trailing partial to control glide at
1.1--3.2 times Fisher's prediction.
When $\gchem<2\gamma$, as in Ni-rich alloys,
both partials glide together at the Fisher stress.
Chemical fluctuations introduce additional pinning through local
variations in the stacking-fault energy and the internal stress field.
These findings establish a mechanistic framework for SRO strengthening
that explicitly accounts for partial dislocation energetics and dynamics.
\end{abstract}

\maketitle

\section{Introduction}

Concentrated face-centred cubic (fcc) alloys such as CrCoNi combine high
strength with exceptional ductility and fracture toughness down to
cryogenic temperatures~\cite{gludovatz2016exceptional,li2019mechanical,liu2022exceptional,george2019high}.
Annealing promotes chemical short-range order (SRO) in these alloys.
SRO increases the stacking-fault energy~\cite{ding2018tunable,zhang2020short,zhu2023effects,andreoli2026chemical}
and has been associated with planar slip~\cite{zhang2020short}.
Yet single-crystal experiments show little change in the yield stress
of CrCoNi following ageing treatments expected to promote
SRO~\cite{li2023evolution}, while quenched and aged
Cr$_{40}$Co$_{30}$Ni$_{30}$ exhibit similar tensile responses despite
the suppression of the fcc--hcp transformation by SRO~\cite{andreoli2026chemical}.
The extent to which SRO strengthens concentrated alloys, and the
underlying physical mechanism, remain unclear.

The classical description of SRO strengthening dates back to
Fisher~\cite{fisher1954strength}.
A dislocation gliding through a chemically ordered crystal shears
the order across its slip plane, leaving a diffuse antiphase boundary
(DAPB) with an energy $\gchem$ per unit area.
Overcoming this energy cost requires an additional resolved shear
stress of $\gchem/b$, where $b$ is the magnitude of the Burgers vector.
This contribution also underlies later theories of solid-solution
strengthening with
SRO~\cite{flinn1958solute,antillon2020chemical,nag2024solute,you2024short},
in which the dislocation overcomes the energy cost as one unit,
regardless of whether it dissociates.

Perfect dislocations in these fcc alloys typically dissociate into
two Shockley partials that contribute differently to the disruption
of chemical order.
The leading partial creates a stacking fault in the ordered crystal,
whereas the trailing partial restores the stacking sequence but leaves
the chemical order sheared.
This partitioning applies at any stacking-fault energy. The
stacking-fault energy determines whether the partials remain coupled.
A low value allows the leading partial to advance ahead of the trailing one.
The consequences of such an energetic asymmetry are well established
for ordered precipitates, which are sheared by weakly or strongly
coupled pairs of matrix dislocations, the leading one creating an
antiphase boundary that the trailing one
removes~\cite{huther1978interaction,reppich1982some}.
In nickel-based superalloys strengthened by ordered $\gamma'$
precipitates (Ni$_3$(Al,Ti) with the L1$_2$ structure), a single
matrix partial entering a precipitate would create a high-energy
fault, and when the stacking-fault energy of the matrix is low the
precipitates are instead sheared by partial dislocations that leave
superlattice stacking faults~\cite{kear1970stacking,leverant1971influence}.
In fcc $(\mathrm{CoNiFe})_{86}(\mathrm{Al}_{7}\mathrm{Ti}_{7})$ alloys
containing L1$_2$ nanoprecipitates, atomistic simulations showed that the leading and trailing partials encounter different fault-energy environments as they traverse the matrix and precipitates. The pronounced stacking-fault energy contrast between the precipitates and matrix was associated with increased resistance to dislocation motion~\cite{ESFANDIARPOUR2025}.
Cohen and Fine discussed the complementary case in fcc alloys,
where the trailing partial encounters a lower resistance to
glide~\cite{cohen1962dislocation}.

In the context of SRO, atomistic simulations of CrCoNi have shown
that the trailing partial leaves local antiphase boundaries
behind~\cite{li2019strengthening} (a cost argued to underlie SRO strengthening in polycrystals~\cite{cao2022local}) and experiences greater resistance
to glide than the leading partial~\cite{li2023local},
with SRO increasing the depinning stress~\cite{naghdi2023dislocation}
and reducing the mobility of edge dislocations~\cite{tian2024short}.
Li et al.~\cite{li2023local} formulated separate force balances for
the two partials but retained a coupled description of the
strengthening stress.
The conditions under which the partials cease to glide together,
and the strengthening mechanism that emerges upon their decoupling,
remain unresolved.

Resolving this question through atomistic simulations requires
distinguishing the mean energetic cost of shearing chemical order
from the effects of simulation geometry and chemical fluctuations.
Stacking-fault ribbons in simulated random alloys are narrower than
elasticity theory predicts, which has been attributed to solute
pinning of the partials~\cite{shih2021stacking,baruffi2023athermal},
but the finite height of the simulation cell also narrows
them~\cite{baruffi2023athermal}, an effect that has been observed but
not modelled.
Chemical fluctuations pin individual
partials~\cite{vaid2022pinning,amin2022edge}. Solid-solution
strengthening theory attributes this pinning to the misfit stress
field of the alloy~\cite{varvenne2016theory,rodney2025elastic},
whereas other work attributes it to fluctuations of the local
stacking-fault energy~\cite{li2023local,liu2026stacking,lee2026local}.
SRO modifies both sources of pinning, which have yet to be compared
for the same chemical configuration.
We therefore establish a unified force-balance framework for the
two partials. We quantify the elastic repulsion and residual force at
equilibrium, the mean
energetic resistance to glide, and the additional pinning arising
from chemical fluctuations.

Here, we investigate the motion of edge dislocations at 300\,K
in Cr--Co--Ni alloys using molecular dynamics simulations with
up to 27 million atoms and a previously developed neuroevolution
potential~\cite{wu2026crconi}.
Trained across the full composition space, the potential accurately
captures elastic constants, stacking-fault energies, and chemical
short-range order, as validated against DFT and experimental data.
We identify a simple energetic criterion, $\gchem>2\gamma$,
for the decoupling of partial dislocations, where $\gamma$ is
the stacking-fault energy.
A companion line-model study~\cite{makinen2026companion} derives the same criterion independently, as a negative effective stacking-fault energy $\gamma-\gamma_{\rm chem}/2$.
At equilibrium, the reduced separation between the partials arises
primarily from the slab geometry rather than chemical ordering,
leaving only a small residual force of approximately
5\,mJ\,m$^{-2}$ associated with chemical disorder.
Under applied stress, equiatomic CrCoNi satisfies the decoupling
criterion, and the trailing partial alone controls glide at stresses
substantially exceeding Fisher's prediction.
In Ni-rich alloys, the criterion is not met despite the development
of SRO, and the two partials glide together at the Fisher stress.
Beyond these mean energetic contributions, comparison between the
two alloy compositions reveals that the internal stress field alone
cannot account for the observed pinning and that fluctuations in
the local stacking-fault energy provide an additional source of
resistance to glide.

\section{Results}

\subsection{Energetic criterion for partial dislocation decoupling}
\label{sec:criterion}

\begin{figure}[H]
\centering
\figfile{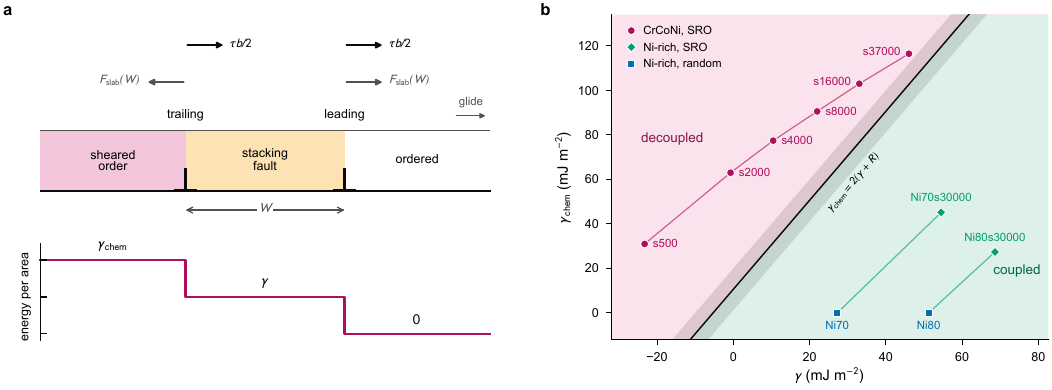}
\caption{\textbf{Energetic criterion for coupled and decoupled glide.}
\textbf{a} A dissociated edge dislocation gliding to the right. The leading partial creates a stacking fault
with energy $\gamma$ per unit area. The trailing partial converts the fault into a DAPB with energy $\gchem$
per unit area. The applied stress exerts a force per unit length of $\tau b/2$ on each partial, and the elastic
repulsion $\Fslab(W)$ pushes them apart.
\textbf{b} Simulated alloy states plotted by their planar energies at 300\,K. Thin lines connect states of the same
composition in order of increasing MD step. The black line marks $\gchem=2(\gamma+R)$ for $R=5.3$\,mJ\,m$^{-2}$.
The grey band spans the boundaries obtained by varying $R$ by one standard deviation ($4.7$\,mJ\,m$^{-2}$).
The mean-force criterion predicts decoupled glide above the boundary and coupled glide below it.}
\label{fig:criterion}
\end{figure}

Glide of the leading and trailing partials produces different changes in planar energy (Fig.~\ref{fig:criterion}a).
The leading partial creates a stacking fault with energy $\gamma$ per unit area. The trailing partial restores the
fcc stacking sequence, leaving the chemical order sheared by a full Burgers vector. The resulting DAPB 
has energy $\gchem$ per unit area. The energy change as the trailing partial passes is therefore
$\gchem-\gamma$ per unit area. Both energies are obtained from mean potential energies at 300\,K (Methods).

The glide component of each partial's Burgers vector is $b/2$, where $b$ is the magnitude of the full Burgers
vector (Supplementary Note~S1). The applied resolved shear stress $\tau$ therefore contributes $\tau b/2$ to
the force per unit length on each partial. Taking forward glide as positive and omitting local pinning gives
\begin{equation}
\begin{aligned}
F_{\rm L}&=\tau\tfrac b2+\Fslab(W)-\gamma-R,\\
F_{\rm T}&=\tau\tfrac b2-\Fslab(W)+\gamma+R-\gchem.
\end{aligned}
\label{eq:forces}
\end{equation}
Here $W$ is the partial separation and $\Fslab(W)$ is the elastic interaction force screened by the free surfaces.
The residual force per unit length $R$ allows for a mean inward force on the ribbon beyond $\gamma$; whether it is
present is tested at rest, where it is also measured (Section~\ref{sec:width}). A positive $\Fslab$ widens the
ribbon, and a positive $R$ narrows it. The term $-\gchem$ enters the force
balance when the trailing partial advances into material already sheared by the leading partial
(Section~\ref{sec:branches} and Supplementary Note~S2).

The net force on the pair, $F_{\rm L}+F_{\rm T}=\tau b-\gchem$, vanishes at Fisher's stress $\tau=\gchem/b$.
At this stress, the force on the leading partial is $\gchem/2-\gamma-R+\Fslab(W)$. As the separation increases,
the elastic interaction tends to zero, and the limiting force on the leading partial is positive when
\begin{equation}
\gchem>2(\gamma+R).
\label{eq:criterion}
\end{equation}
Above this boundary, a forward force persists on the leading partial at large separation, and continued glide
of the full dislocation requires the trailing partial to advance independently. Below the boundary, the limiting
force on the leading partial at Fisher's stress is negative, favouring coupled glide at a finite separation.

Including the effective pinning forces per unit length $f_{\rm L}$ and $f_{\rm T}$ opposing forward glide gives
\begin{equation}
\tau_c=
\begin{cases}
\dfrac{2(\gchem-\gamma-R)+2f_{\rm T}}{b} & \text{(decoupled)},\\[2ex]
\dfrac{\gchem+f_{\rm L}+f_{\rm T}}{b} & \text{(coupled)}.
\end{cases}
\label{eq:law}
\end{equation}
In the decoupled regime, the trailing partial controls the threshold once the elastic interaction is negligible.
For coupled glide, the threshold is set by the net force on the pair. Before including pinning, the decoupled
threshold exceeds Fisher's stress by $[\gchem-2(\gamma+R)]/b$. These two regimes are analogous to coupled and
decoupled shearing of ordered precipitates~\cite{reppich1982some,kear1970stacking}.

Equation~(\ref{eq:criterion}) compares mean energies, and Eq.~(\ref{eq:law}) incorporates pinning in the glide
thresholds. The leading partial escapes before the pair can glide together if the stress needed to overcome its
own pinning at large separation, $2(\gamma+R+f_{\rm L})/b$, is below the coupled threshold. This condition is
$\gchem-2(\gamma+R)>f_{\rm L}-f_{\rm T}$. Equal pinning forces on the two partials leave the boundary given by
Eq.~(\ref{eq:criterion}) unchanged. On either side of that boundary, the glide threshold is the larger of the
two expressions in Eq.~(\ref{eq:law}). Unequal pinning shifts the boundary by $f_{\rm L}-f_{\rm T}$.
The weak attraction between widely separated partials is below 0.5\,mJ\,m$^{-2}$ in the thin slab
(Supplementary Note~S1). It shifts the boundary by at most twice that value in favour of coupled glide.
This shift vanishes in an infinite crystal. Equation~(\ref{eq:criterion}) identifies the branch only when the
margin $\gchem-2(\gamma+R)$ exceeds the difference between the two pinning forces. Closer to the boundary,
pinning determines the branch, which we identify from the simulations (Section~\ref{sec:branches}).

We generated the SRO states at 300\,K using hybrid molecular dynamics and Monte Carlo (MD/MC) in a fully periodic
cell containing 6.6 million atoms. The cell measured approximately 80\,nm along the glide direction, 40\,nm along
the dislocation line and 23\,nm normal to the glide plane. Every 100 MD steps, a Monte Carlo cycle attempted about
$5\times10^5$ swaps. We used the resulting chemistry in dislocation slabs with the same dimensions, with two or
four times the thickness, or with twice the length along the glide direction. The slabs contained
6.6--26.6 million atoms (Methods).

Figure~\ref{fig:criterion}b locates the alloy states relative to the boundary for $R=5.3$\,mJ\,m$^{-2}$.
All six equiatomic CrCoNi states sampled for glide simulations (s500, s2000, s4000, s8000, s16000 and s37000)
lie on the decoupled side of the boundary. The labels indicate the MD step at which each state was sampled.
We obtained s500 from a repeat of the early part of the run with more frequent snapshots. By step 37{,}000,
the main run had attempted about 30 swaps per atom. The sum of the absolute first-shell Warren--Cowley
parameters~\cite{cowley1950approximate}, $\sum_{i,j}|\alpha^{(1)}_{ij}|$, increases from 0.53 to 2.02, with the
largest contributions coming from Cr--Cr and Co--Ni avoidance and Cr--Co and Ni--Ni preference
(Supplementary Fig.~S1 and Supplementary Table~S1). As $\gamma$ rises from $-23$ to $46$\,mJ\,m$^{-2}$
and $\gchem$ from $31$ to $117$\,mJ\,m$^{-2}$, the energy margin $\gchem-2(\gamma+R)$ decreases through
$67$, $54$, $46$, $36$, $26$ and $14$\,mJ\,m$^{-2}$. By Eq.~(\ref{eq:criterion}), s37000 is the closest state
to the boundary and lies on the decoupled side with a margin of 14\,mJ\,m$^{-2}$. This margin is smaller than the
pinning forces measured in Section~\ref{sec:pin}, which reach 40\,mJ\,m$^{-2}$. The difference in pinning between the
partials could therefore exceed the margin. We use the glide simulations to establish its branch.

The ordered Cr$_{15}$Co$_{15}$Ni$_{70}$ and Cr$_{10}$Co$_{10}$Ni$_{80}$ states sampled at step 30{,}000
(Ni70s30000 and Ni80s30000) lie in the coupled regime. Their Warren--Cowley sums are 3.16 and 2.53, respectively.
Ordering raises $\gamma$ from $27$ to $55$\,mJ\,m$^{-2}$ for Ni70 and from $51$ to $69$\,mJ\,m$^{-2}$
for Ni80, relative to the random reference alloys ($\gchem=0$). The ordered states have $\gchem=45$ and
$27$\,mJ\,m$^{-2}$, giving energy margins of approximately $-75$ and $-120$\,mJ\,m$^{-2}$, respectively
(Supplementary Table~S1). Before comparing the predicted glide thresholds with the simulations, we use the
ribbon width at rest to test the screened elastic interaction and estimate $R$.

\subsection{Elastic screening and the stacking-fault width at rest}
\label{sec:width}

\begin{figure}[H]
\centering
\figfile{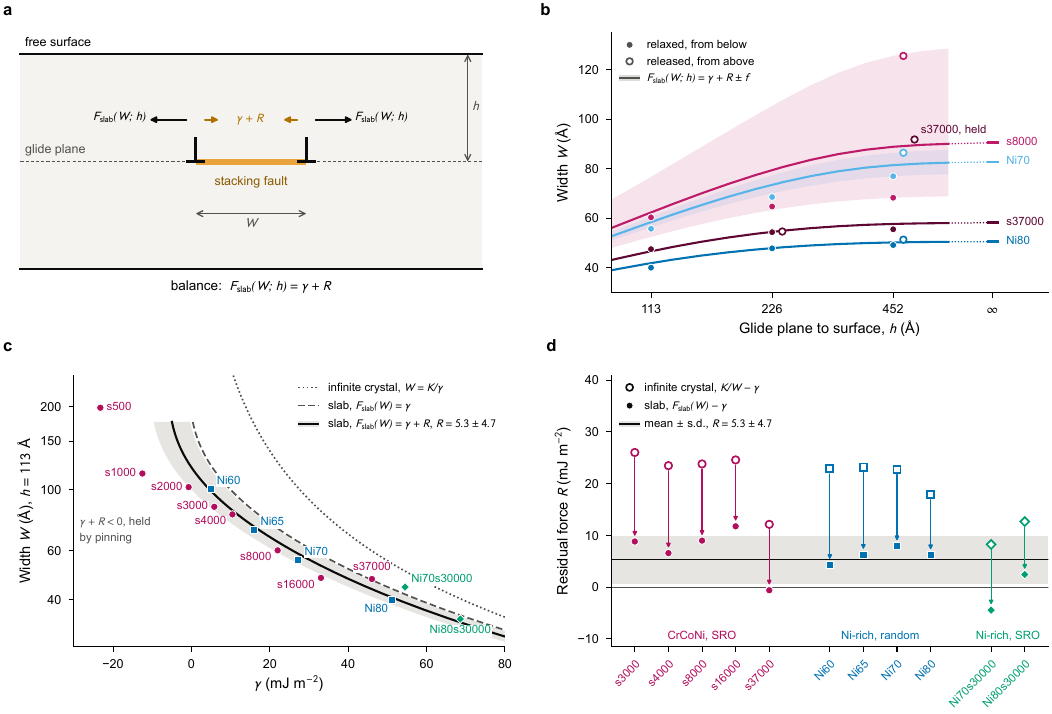}
\caption{\textbf{Elastic screening and the stacking-fault width at rest.}
\textbf{a} Dissociated edge dislocation in a slab with free surfaces at a distance $h$ from the glide plane.
The screened repulsion $\Fslab(W;h)$ pushes the partials apart, and $\gamma+R$ draws them together.
\textbf{b} Width as a function of $h$ for s8000 and Ni70, and for s37000 and Ni80, each measured on one glide plane.
Filled symbols show widths reached from below during relaxation. Open symbols show widths reached from above after
release of an Escaig stress. The lines solve $\Fslab(W;h)=\gamma+R$, using the window at $h=452$\,\AA{} to obtain
$\gamma+R$. For s37000, we use the window at 226\,\AA, where the two endpoints nearly coincide.
At $h=452$\,\AA{}, pinning holds the released ribbon at 92\,\AA. The bands include $\pm f$ where
$f\ge2$\,mJ\,m$^{-2}$. The marks at the right show the $h\to\infty$ limit.
\textbf{c} Width as a function of $\gamma$ for all states in the thin slab ($h=113$\,\AA), including the
additional states s1000, s3000, Ni60 and Ni65. The curves use the elastic constants of CrCoNi and show the
infinite-crystal prediction and the slab predictions with and without $R$. The mean and standard deviation of
$R$ come from \textbf{d}. In s500 and s1000, $\gamma+R<0$ and pinning holds the ribbon.
\textbf{d} Residual force for the eleven alloys with $\gamma>0$, estimated from infinite-crystal and slab elasticity.
The arrows show the reduction due to screening. The band shows the mean and standard deviation,
$R=5.3\pm4.7$\,mJ\,m$^{-2}$.}
\label{fig:width}
\end{figure}

At rest ($\tau=0$), the elastic repulsion and the inward force $\gamma+R$ on the leading partial must balance
to within the pinning force per unit length $f$, as follows from Eq.~(\ref{eq:forces}),
\begin{equation}
\Fslab(W;h)=\gamma+R\pm f.
\label{eq:balance}
\end{equation}
Pinning opposes changes in width in either direction, allowing the ribbon to rest within a window of widths.
The endpoint it reaches depends on whether the ribbon opens or closes, as predicted and observed in simulations
of independently pinned partials in a random alloy~\cite{vaid2022pinning}. A residual force $R$ would act in
the same direction during both opening and closing, shifting the force balance. The width at rest thus probes
the elastic interaction and tests for the presence of a residual force (Fig.~\ref{fig:width}a).

In simulations of concentrated alloys, the width falls below the infinite-crystal estimate $K/\gamma$, where $K$
is the elastic interaction coefficient, and remains finite even for $\gamma\le0$. Previous studies of random
alloys attributed finite widths at nonpositive $\gamma$ to pinning. Shih et al.\ found finite widths in random
NiCo with zero or negative mean $\gamma$. They attributed the resistance to partial motion to interactions
between the partial cores and solutes and to variations in the local fault energy~\cite{shih2021stacking}.
In a random NiCoCr model with $\gamma<0$, Baruffi et al.\ found that solute pinning holds the partials at 0\,K.
At room temperature, the partials overcome this pinning within a nanosecond~\cite{baruffi2023athermal}.

Both studies compared the measured widths with predictions for an infinite elastic medium with periodicity
along the glide direction. The simulation boundaries were 260 and 135\,\AA{} from the glide plane, respectively,
with fixed atomic layers at the boundaries in the first study. Baruffi et al.\ also examined the corresponding
average-atom alloy, which has no solute fluctuations. The finite cell alone reduced the equilibrium spacing
between neighbouring partials from 84 to 63\,\AA. Increasing the cell height to 1536\,\AA{} brought the spacing
back to 80\,\AA. Slab cells with boundaries 60--260\,\AA{} from the glide plane are common in simulations of
concentrated alloys~\cite{shih2021stacking,vaid2022pinning,amin2022edge,naghdi2023dislocation,baruffi2023athermal}.
Widths from such cells have been compared with infinite-medium elasticity~\cite{shih2021stacking,vaid2022pinning}
or interpreted in terms of changes in the fault energy~\cite{naghdi2023dislocation}. The elastic repulsion
used in these comparisons omitted the effect of the cell boundaries.

Free surfaces screen the repulsion between the partials, as analysed for dissociated dislocations in thin
foils~\cite{bonnet2006dissociation}. We derive the screening correction for the simulation
slab and show that it accounts for most of the width discrepancy. We then use the screened force balance
to distinguish pinning from the residual force $R$. Dimensional analysis gives the screened repulsion in terms
of the ratio $u=W/h$,
\begin{equation}
\begin{gathered}
\Fslab(W;h)=\frac{K}{W}\,\varphi(u),\\
\varphi(u)=1-\frac{u}{\pi K}\int_0^\infty\mathbf b_2\cdot\left[\mathbf L_\infty-\mathbf L(s)\right]\mathbf b_1
\,\sin(su)\,\mathrm ds .
\end{gathered}
\label{eq:fslab}
\end{equation}
Here $h$ is the distance from the glide plane to each free surface, and $\mathbf b_1$ and $\mathbf b_2$ are the
Burgers vectors of the two partials. The real symmetric $3\times3$ matrix $\mathbf L(s)$ describes the stiffness
of the slab against slip on the glide plane, with $s=kh$. For traction-free surfaces at $\pm h$, a slip
$\mathbf U\cos kx$ across the glide plane produces a traction $-k\,\mathbf L(kh)\,\mathbf U\cos kx$ on that plane.
As $s\to\infty$, $\mathbf L(s)$ approaches the infinite-crystal stiffness $\mathbf L_\infty$. For the NEP elastic
constants, this limit gives the anisotropic interaction coefficient
$K=\mathbf b_2\cdot\mathbf L_\infty\mathbf b_1/\pi=2763$\,mJ\,m$^{-2}$\,\AA{}~\cite{hirth1982theory}.
The symmetry of $\mathbf L$ makes $\Fslab$ independent of which partial leads. Supplementary Note~S1 derives
$\mathbf L(s)$ using the Stroh formalism~\cite{stroh1958dislocations}, checks $\varphi$ against closed-form
solutions from isotropic elasticity and describes how we include the periodic images along $x$.

The screening function is 1 at $u=0$ and is well approximated by $1-1.5\,u^2$ for $u\lesssim0.3$.
It falls to 0.71 at $W=h/2$ and 0.28 at $W=h$. The width comes within 5\% of its infinite-crystal value
$W_\infty$ only for $h\gtrsim5W_\infty$. As $\gamma\to0$, none of the simulated slabs satisfies this condition.

We measure both ends of the window defined by Eq.~(\ref{eq:balance}) on each glide plane. During the initial
relaxation, the ribbon opens to the narrow end $W_{\rm lo}$. To measure the wide end $W_{\rm hi}$, we first widen
the ribbon with an Escaig stress. We then remove the stress and let the ribbon close until it stops (Methods).
The release traces show that the width settles within 25\,ps in the thin slab and 80\,ps in the thick slab
(Supplementary Fig.~S2). It then remains constant
for the rest of the 300\,ps run, apart from two late changes of about 10\,\AA. The two endpoints give
\begin{equation}
\begin{aligned}
&f=\tfrac12\left[\Fslab(W_{\rm lo})-\Fslab(W_{\rm hi})\right],\\
&\gamma+R=\tfrac12\left[\Fslab(W_{\rm lo})+\Fslab(W_{\rm hi})\right].
\end{aligned}
\label{eq:window}
\end{equation}
Equation~(\ref{eq:window}) assumes equal pinning forces at the two endpoints. To predict the dependence on slab
thickness, we need only the sum $\gamma+R$. We obtain it from the window at a single thickness ($h=452$\,\AA)
and solve $\Fslab(W;h)=\gamma+R$ for $W$ at each $h$. The predicted increase in relaxed width with slab thickness
agrees with the measurements for two SRO states and two random alloys with similar $\gamma$
(Fig.~\ref{fig:width}b).
For s37000, we obtain $\gamma+R$ from the window at $h=226$\,\AA. The released and relaxed widths there are
54.6 and 54.3\,\AA, respectively. With the two widths so close, the estimate of $\gamma+R$ is insensitive to how
pinning acts at the endpoints. This estimate gives a balance width of 58\,\AA{} at $h=452$\,\AA, close to the
relaxed width of 55.5\,\AA{} at that thickness. At $h=452$\,\AA, the released ribbon closes from 147 to 92\,\AA{}
and stays there for the remaining 250\,ps. The elastic repulsion at 92\,\AA{} is 18.5\,mJ\,m$^{-2}$ below the
$\gamma+R$ obtained at $h=226$\,\AA. In the other three states, $\gamma+R$ is independent of $h$. On this basis,
we attribute the separation between the endpoints in s37000 to pinning at the wide end alone. The two endpoints
at $h=452$\,\AA{} are also consistent with symmetric pinning about a smaller $\gamma+R$, so identifying the
asymmetry requires the estimate from the thinner slab. The force half-width $f$ measures pinning at rest.

Having tested the elastic interaction against the thickness series, we use the relaxed widths in the thin slab
($h=113$\,\AA), the reference geometry for the glide simulations, to estimate $R$ for each alloy.
Figure~\ref{fig:width}c plots these widths against $\gamma$. The additional states s1000, s3000 and random
Ni60 and Ni65 fill in the range of $\gamma$ covered by the alloys used in the glide simulations
(Section~\ref{sec:branches}). In equiatomic CrCoNi, the relaxed ribbons narrow with increasing order, from
102\,\AA{} in s2000 to 48\,\AA{} in s37000 (Supplementary Fig.~S3). The widths of SRO states and random
alloys with the same $\gamma$ agree within the scatter. The measured widths lie well below the
infinite-crystal estimate $K/\gamma$. The slab balance with $\gamma$ alone (dashed curve) accounts for most of
the difference. The measured widths generally remain below this curve, indicating a small residual inward force
$R$. The ribbons in s500 and s1000 arrest at finite widths of 198 and 114\,\AA, respectively. In these states,
$\gamma+R<0$, so the ribbon no longer pulls the partials together and the slab balance has no solution. Pinning
holds the ribbons at their measured widths.

We estimate the mean $R$ using only the alloys with $\gamma>0$. These alloys have a slab force balance even
when $R$ is omitted, as shown by the dashed curve in Fig.~\ref{fig:width}c, so the selection is independent of
$R$. For each measured width, we calculate the residual force $\Fslab(W)-\gamma$ and take $R$ as the mean
across the alloys (Fig.~\ref{fig:width}d). The infinite-crystal estimate $K/W-\gamma$ ranges from 8 to
26\,mJ\,m$^{-2}$. Accounting for slab screening reduces the residual to $R=5.3\pm4.7$\,mJ\,m$^{-2}$ (mean
and standard deviation) across the eleven alloys. The means are 4.8\,mJ\,m$^{-2}$ for the seven SRO states and
6.2\,mJ\,m$^{-2}$ for the four random alloys. Using the mean $R$, the slab balance $\Fslab(W;h)=\gamma+R$
(solid curve in Fig.~\ref{fig:width}c) follows the measured widths across the range of $\gamma$ within the
spread of $R$.

We use three tests to assess whether pinning or the measurement procedure could account for $R$. Because pinning
opposes motion in either direction, if $\gamma$ were the only inward force, a closing ribbon would stop at or
before reaching the width where $\Fslab=\gamma$. In the thin slab, we approached the rest width from both sides
on four glide planes each for s8000 and Ni70. Ribbons approaching from above stopped at widths of 55--71 and
54--59\,\AA, respectively. On all eight planes, these widths are smaller than the values at which $\Fslab$
balances $\gamma$ alone, 72 and 64\,\AA, respectively (Supplementary Fig.~S2c, d). The ribbon therefore
experiences an additional inward force during both opening and closing. Pinning always opposes the current
direction of motion.

The relaxed widths used to estimate the mean $R$ are reached from below, so the inferred force includes pinning
at the narrow end wherever a window opens. In the thin slab, the widths reached from below for s8000 and Ni70
are on average at least as large as those reached from above, indicating that this pinning contribution is absent.
Among the other alloys, only the three widest ribbons, in s3000, s4000 and Ni60 (81--101\,\AA), have a restoring
force that varies as weakly with width as in the thick-slab ribbons with open windows. Excluding these three states
lowers the mean from 5.3 to 4.8\,mJ\,m$^{-2}$.

The other two tests probe the force calculation and the width measurement (Supplementary Fig.~S4). An error
in the screened repulsion would give different residuals at different slab thicknesses, because screening is
much stronger in the thin slab. For s8000, averaging the window midpoints over four glide planes gives
$R=4.4\pm1.0$\,mJ\,m$^{-2}$ in the thick slab and $4.0\pm2.6$\,mJ\,m$^{-2}$ in the thin slab. For random
Ni70, the corresponding values are $6.5\pm0.7$ and $5.9\pm0.6$\,mJ\,m$^{-2}$. The estimates agree within
uncertainty and are close to the mean across alloys. Pure Ni provides a control free of chemical disorder.
Once the applied Escaig force is accounted for, the widths should follow the slab balance with $\gamma$ alone.
Using the same simulation and width measurement procedures as for the alloys at 300\,K, we vary the Escaig
stress to obtain widths from 23 to 67\,\AA{} in pure Ni. The resulting $R=-0.5\pm0.7$\,mJ\,m$^{-2}$ is
consistent with zero.

Together, the three tests identify $R$ as a small inward force associated with chemical disorder. Its magnitude
is the same in alloys with and without SRO within the scatter. Once elastic screening is accounted for, alloy
chemistry affects the width at rest in two ways. Pinning sets the width window and holds the ribbons in s500 and
s1000, and $R$ shifts the force balance.

We apply the same mean $R$ to the three states with $\gamma<0$, which were excluded from the fit. Using their
individual widths would give 10\,mJ\,m$^{-2}$ for s2000, near the upper end of the spread, and 23 and
19\,mJ\,m$^{-2}$ for s500 and s1000, respectively. For the latter two states, the pinning force that arrests
the ribbon contributes to the apparent residual. The contribution from $R$ is about one-tenth of the predicted
glide threshold for these states (Section~\ref{sec:branches}), so even its full spread changes the prediction
by less than 0.04\,GPa. At rest, SRO therefore influences the width through $\gamma$ alone. With
$R=5.3\pm4.7$\,mJ\,m$^{-2}$ fixed by the static measurements, Eq.~(\ref{eq:law}) predicts the mean-energy part of the
glide thresholds without an adjustable parameter, and the simulations measure what pinning adds.

\subsection{Coupled and decoupled glide under applied stress}
\label{sec:branches}

We drove the dislocations at constant resolved shear stress in slabs containing 6.6--13.3 million atoms.
We inserted the dislocation at $x_0$, preserving the registry of the Monte Carlo chemical configuration across
the glide plane. The two partials initially separate symmetrically about $x_0$. As the trailing partial advances
towards $x_0$, it removes the stacking fault it created during dissociation. Beyond $x_0$, it incurs the planar
energy change $\gchem-\gamma$. We therefore determine its glide threshold from its motion after it reaches $x_0$.

Periodicity along the glide direction also affects the trailing partial. The leading partial repels it
backwards, while the periodic image of the leading partial behind it pushes it forwards. Once the ribbon
extends beyond half the cell length, the image is closer to the trailing partial than the leading partial
itself. A stress probe at the stationary trailing partial measures a forward stress of 0.02--0.03\,GPa when the
image is 500\,\AA{} behind it and 0.05--0.09\,GPa when the image is within 400\,\AA{} (Supplementary Fig.~S5).
This stress can depin a trailing partial held just below its threshold. In the equiatomic states, we therefore
stop the leading partial with a band of fixed atoms half a cell ahead, where the opposing forces cancel.
For runs without the band, we analyse the motion only while $W\le L_x/2$. Supplementary Note~S2 describes the
tests for both effects, and the Methods define the criteria for classifying a run as gliding or held.

\begin{figure*}[tp]
\centering
\figfile{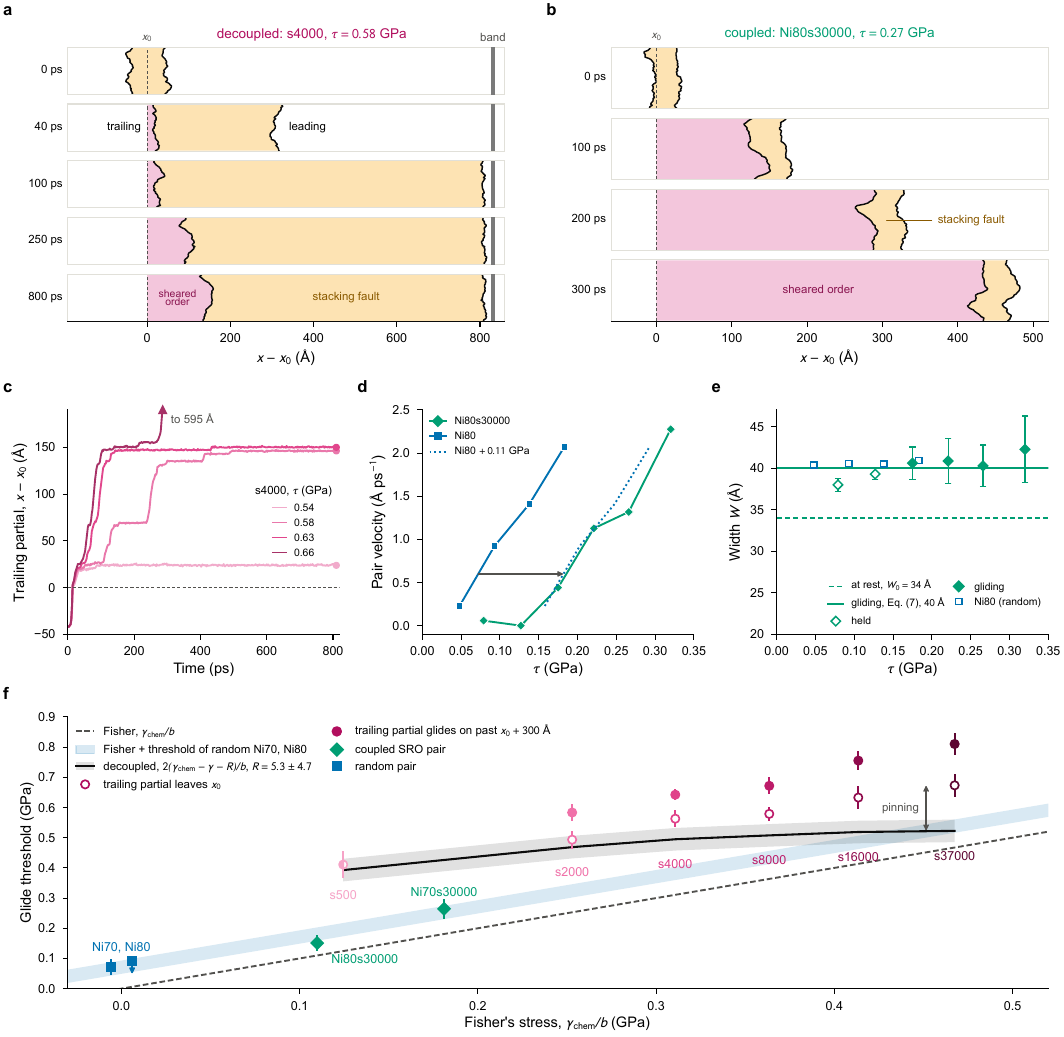}
\caption{\textbf{Coupled and decoupled glide under applied stress.}
\textbf{a} Decoupled glide in s4000 at 0.58\,GPa (160\,nm cell), with the leading partial stopped by a band of fixed
atoms half a cell ahead: top views of the two partial lines at successive times (40\,nm of line, compressed vertically).
\textbf{b} Coupled glide in Ni80s30000 at 0.27\,GPa (80\,nm cell), viewed as in \textbf{a}.
\textbf{c} Trailing partial in s4000, averaged along the line, at four stresses (160\,nm cell with the band).
\textbf{d} Pair velocity and \textbf{e} pair width over the final 100\,ps in Ni80s30000 and random Ni80. The arrow in
\textbf{d} shifts the Ni80 curve by $\gchem/b=0.11$\,GPa. The lines in \textbf{e} give the width at rest and the
gliding width of Eq.~(\ref{eq:coupled}), and the bars the standard deviation across frames.
\textbf{f} Glide thresholds against Fisher's stress $\gchem/b$. Bars span the highest stress at which the partial or
pair stays pinned and the lowest at which it moves, over both cell lengths for open circles and in the 160\,nm cell
for filled ones. Arrows mark one-sided bounds. In s500 one stress both starts and sustains glide (half-filled circle).
The blue band, Fisher's stress plus the thresholds of the random Ni70 and Ni80 pairs, represents pinning without SRO.}
\label{fig:branches}
\end{figure*}

All six equiatomic states exhibit decoupled glide. In the cell twice the usual length ($L_x=160$\,nm), the
leading partial in s4000 reaches the band within 100\,ps. The trailing partial reaches $x_0$ within 15\,ps
and is pinned about 20\,\AA{} beyond it (Fig.~\ref{fig:branches}a,c). At 0.54\,GPa, it remains there for
700\,ps. At 0.58\,GPa, it depins after 100\,ps, advances in steps and stops 145\,\AA{} beyond $x_0$.
At 0.63\,GPa, it reaches the same obstacle within 150\,ps and stays there for 650\,ps. At 0.66\,GPa, it
passes the obstacle. These runs bracket the threshold for leaving $x_0$ at 0.54--0.58\,GPa. A stronger
obstacle farther along the path sets the threshold for sustained glide at 0.63--0.66\,GPa. When we ramp the
stress with the leading partial held at the band, the trailing partial depins abruptly at a distinct stress.
In runs with two Langevin seeds, the trailing partials leave $x_0$ within 10\,ps of each other (Supplementary Fig.~S5c).

The leading partial also moves first in s37000, the state closest to the boundary. At stresses below the
trailing partial's threshold, the leading partial opens the ribbon to 250--360\,\AA{} while the trailing
partial stays within 40\,\AA{} of $x_0$. Obstacles arrest the leading partial along the path. In the 80\,nm
cell, it remains short of the band even at 0.73\,GPa. Supplementary Table~S2 gives the threshold brackets
for all states, and Supplementary Fig.~S6 shows the trailing-partial runs behind them for the
equiatomic states. A slab four times thicker and a dislocation line 80\,nm long also give decoupled glide
(Supplementary Fig.~S7).

The Ni-rich states exhibit coupled glide. In Ni80s30000, $\gchem=27.4$\,mJ\,m$^{-2}$ is far below
$2\gamma=137$\,mJ\,m$^{-2}$. The stacking fault pulls the trailing partial forwards, and Eq.~(\ref{eq:law})
predicts coupled glide at a threshold $\gchem/b=0.11$\,GPa above that of the random alloy of the same
composition. To determine the motion of the pair, we assume that both partials glide at a common velocity $v$,
have the same drag coefficient $B$ per unit length and experience equal pinning. Equating each glide force
in Eq.~(\ref{eq:forces}), after subtracting the pinning force, to $Bv$ and taking the sum and difference gives
\begin{equation}
\begin{aligned}
&v=\frac{b}{2B}\left(\tau-\tau_{\rm p}-\frac{\gchem}{b}\right),\\
&\Fslab(W_{\rm g})=\gamma+R-\frac{\gchem}{2}.
\end{aligned}
\label{eq:coupled}
\end{equation}
Here $\tau_{\rm p}$ is the pinning stress of the pair. Unequal pinning adds $(f_{\rm L}-f_{\rm T})/2$ to the
second line. The model predicts that SRO shifts the velocity curve by $\gchem/b$ while preserving its slope.
The gliding width $W_{\rm g}$ is independent of stress and exceeds the width at rest, given by
$\Fslab(W_0)=\gamma+R$, because the trailing partial pushes the leading partial forwards during glide.
In an infinite crystal the widening diverges as $\gchem\to2(\gamma+R)$, where the coupled branch ends. In the slab
the weak attraction at large widths delays this by less than 1\,mJ\,m$^{-2}$ in $\gchem$ (Section~\ref{sec:criterion}).

The simulations support all three predictions. In Ni80s30000, the two partials translate together at nearly
constant separation (Fig.~\ref{fig:branches}b). The ordered pair remains pinned at 0.08 and 0.13\,GPa and
glides from 0.18\,GPa. The random Ni80 pair glides from 0.09\,GPa. Above threshold, the ordered pair's velocity
curve follows that of the random pair shifted by 0.11--0.14\,GPa, with a nearly linear rise over the
0.1--0.2\,GPa stress span covered by the runs (Fig.~\ref{fig:branches}d). Line models of dissociated
dislocations place their motion near the threshold in the depinning class of a single elastic
line~\cite{alava2026internal}. The three or four stress values per alloy leave the exponent $\beta$ in
$v\propto(\tau-\tau_c)^\beta$ and its thermal rounding unresolved. The shift by $\gchem/b$ applies to the
whole curve, independently of this near-threshold behaviour.

For Ni80s30000, $R=2.5$\,mJ\,m$^{-2}$ from its own rest width $W_0=34.0$\,\AA{} gives a predicted gliding
width $W_{\rm g}=40.0$\,\AA{} in Eq.~(\ref{eq:coupled}). The measured widths are 40.3--42.3\,\AA{} at
0.18--0.32\,GPa (Fig.~\ref{fig:branches}e). The random Ni80 pair retains its width of 40\,\AA{} both at rest
and during glide.

Ni70s30000 ($\gchem/b=0.18$\,GPa) shows the same behaviour. The ordered pair remains pinned up to 0.24\,GPa,
advances intermittently at 0.29\,GPa and glides steadily from 0.35\,GPa. The random Ni70 pair glides from
0.09\,GPa. Shifting the random pair's velocity curve by 0.20--0.21\,GPa gives the velocity of the ordered
pair. Its ribbon widens from 44.4\,\AA{} at rest to 57--58\,\AA{} in steady glide. This width lies between
the predictions of 54 and 64\,\AA{} from Eq.~(\ref{eq:coupled}), using the mean $R$ and the value
$R=-4.4$\,mJ\,m$^{-2}$ from its own width at rest, respectively.

Plotting the thresholds against Fisher's stress reveals both branches (Fig.~\ref{fig:branches}f). The thresholds
of coupled SRO pairs and random pairs follow $\gchem/b$ plus the pinning stress of the random pairs. In equiatomic
CrCoNi, the thresholds are 1.4--2 times Fisher's value from s2000 to s37000 and more than three times that value
in s500, where $\gamma$ is negative. As $\gchem$ and $\gamma$ rise together from s2000 to s37000, the predicted
decoupled threshold $2(\gchem-\gamma-R)/b$ increases from 0.47 to 0.52\,GPa. Over the same range, Fisher's stress
$\gchem/b$ nearly doubles.

In s500 and s2000, the stress at which the trailing partial leaves $x_0$ agrees with the prediction within the
uncertainty in $R$. From s4000 onwards, the departure stress exceeds the prediction by an amount that grows
with order. The measured stresses are 0.54--0.60\,GPa in s4000 and s8000, compared with predicted values of
0.49--0.51\,GPa, and 0.60--0.71\,GPa in s16000 and s37000, compared with a predicted value of 0.52\,GPa.
The two cell lengths place $x_0$ in different local chemical environments and give thresholds within
0.05\,GPa of each other. Beyond $x_0$, the trailing partial shears the chemical order. In the 160\,nm cells
of s2000--s37000, an obstacle arrests it 140--170\,\AA{} beyond $x_0$. The obstacle is common to these states,
which are snapshots of the same Monte Carlo run. The stress required for glide beyond $x_0+300$\,\AA{} is
0.56--0.61\,GPa in s2000, 0.63--0.66 and 0.65--0.70\,GPa in s4000 and s8000, and 0.73--0.78 and
0.78--0.84\,GPa in s16000 and s37000, respectively.

A single-line description captures the coupled branch. In the decoupled branch, the trailing partial sets
the glide threshold. Pinning adds different stresses to the mean energetic resistance in the two branches.
The coupled SRO pairs experience approximately the same pinning as the random pairs, with velocity curves
shifted by at most 0.03\,GPa more than $\gchem/b$. In the decoupled states, the additional stress required
to depin the trailing partial grows with order. This excess appears from s4000 onwards for the onset of glide
and from s2000 for sustained glide, and we next examine how chemical fluctuations give rise to it.

\subsection{Pinning depends on both the misfit stress field and the local fault energy}
\label{sec:pin}

The pinning forces $f_{\rm L}$ and $f_{\rm T}$ in Eq.~(\ref{eq:law}) account for the stress beyond the mean energetic
resistance. Pinning raises the onset stress in the strongly ordered equiatomic states, further raises the stress
needed for sustained glide and determines the stress up to which a coupled pair remains pinned. Elastic theories
of solid-solution strengthening calculate pinning from the interaction between solute misfit and the dislocation
pressure field~\cite{varvenne2016theory}. An equivalent description treats the dislocation as moving through the
alloy's internal stress field~\cite{geslin2021microelasticity}. In the extension to SRO, clustering strengthens
this field and ordering weakens it~\cite{rodney2025elastic}. Other work treats the fault energy as a local
quantity~\cite{smith2016atomic} whose fluctuations pin the partials~\cite{li2023local,liu2026stacking,lee2026local}.
In NiCoCr, these fluctuations were found to dominate over elastic misfit by comparing the resistance fitted to
simulated line shapes with an analytical misfit model~\cite{li2023local}. The stress field of the same atoms
was left out of this comparison. Elastic models that include SRO assume undissociated
dislocations~\cite{rodney2025elastic}. Models of partial dislocations have considered fault-energy fluctuations
alone~\cite{liu2026stacking} or treated the two sources of pinning as independent contributions~\cite{lee2026local}.
A direct comparison for the same atomic configuration can establish how the two channels pin a dissociated
dislocation and how SRO affects each.

\begin{figure}[H]
\centering
\figfile{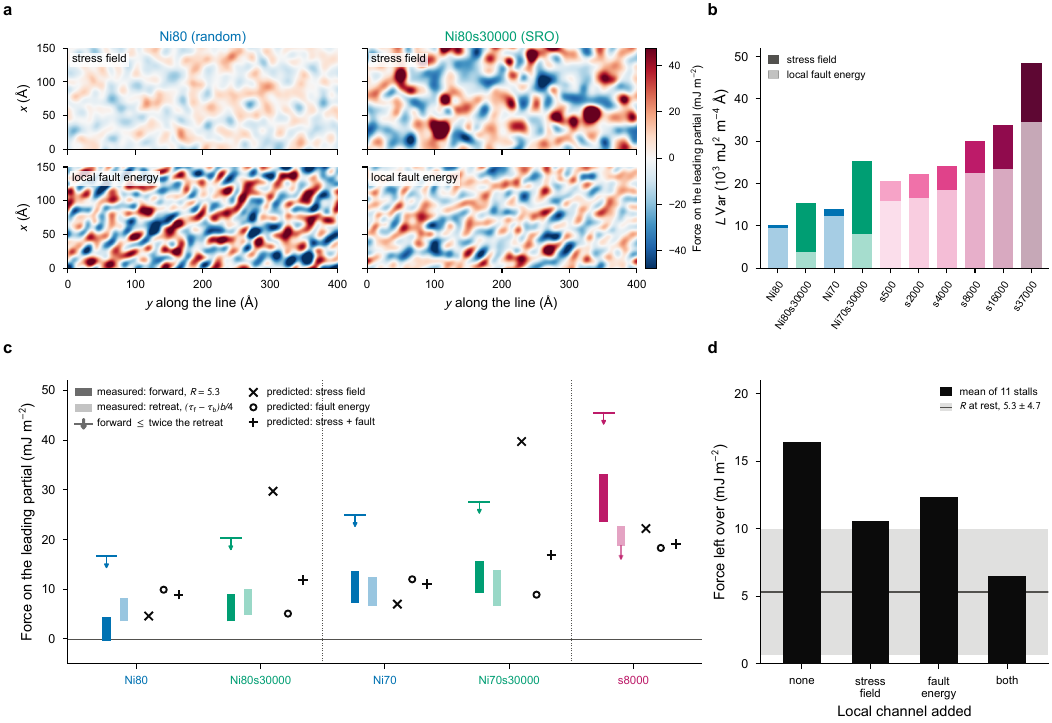}
\caption{\textbf{Pinning depends on both the misfit stress field and the local fault energy.}
\textbf{a} The two local forces on the leading partial on the glide plane of random Ni80 and of Ni80s30000 ($s=6$\,\AA),
from the stress field and from the local fault energy, on one colour scale.
\textbf{b} Stacked contributions to the channel strength $L\,{\rm Var}$ on the leading partial
($s=6$\,\AA, $L=80$\,\AA).
\textbf{c} Force on the lone leading partial, measured from the forward thresholds, which use $R$, and from the retreat
test, which needs none, against the forces predicted from each channel with the calibration on the trailing partials of the
equiatomic states (Supplementary Fig.~S8). Because the backward pinning cannot be negative, the retreat also caps the
forward force at twice its value.
\textbf{d} Residual force on the stalled lone leading partial before and after accounting for the local channels.
The values are averaged over the 11 stalls and compared with $R$ at rest. The scatter across stalls is about
9\,mJ\,m$^{-2}$.}
\label{fig:pinning}
\end{figure}

We mapped both channels on the glide plane of a defect-free crystal with the same chemical configuration as in
the dislocation runs (Methods). We use a Gaussian of width $s$ to smooth the per-atom stresses $\sigma_i$ in
the two layers at the plane and the per-atom energy changes $\Delta E_i$ caused by a shift of one leading-partial
Burgers vector,
\begin{equation}
\begin{gathered}
\bar\sigma(\mathbf r)=\frac{\sum_i w_s(\mathbf r-\mathbf r_i)\,\sigma_i}{\sum_i w_s(\mathbf r-\mathbf r_i)},\\
\gamma_{\rm L}(\mathbf r)=\sum_i\frac{w_s(\mathbf r-\mathbf r_i)}{2\pi s^2}\,\Delta E_i,\\
w_s(\mathbf r)=e^{-r^2/2s^2},
\end{gathered}
\label{eq:smooth}
\end{equation}
The first expression is a local stress average, and the second gives an energy per unit area. Each field
contributes a glide force per unit length on a partial. The stress field exerts a Peach--Koehler force equal to the
resolved shear stress times the Burgers-vector magnitude. On the leading partial, it is $f^{\sigma}_{\rm L}=b_p(\bar\sigma_{xz}\cos30^\circ+\bar\sigma_{yz}\sin30^\circ)$, with $b_p$ the
magnitude of the partial Burgers vector and $30^\circ$ its angle to the glide direction. The fault energy acts as $\gamma$
does in Eq.~(\ref{eq:forces}). A partial that advances by $\mathrm dx$ creates a fault of area $\mathrm dx$ per unit length
of line, so a local fault energy $\gamma_{\rm L}$ resists it with a force $\gamma_{\rm L}$ per unit length. The mean of this
force is the $\gamma$ of Eq.~(\ref{eq:forces}), and its fluctuation $f^{\gamma}_{\rm L}=-(\gamma_{\rm L}-\langle\gamma_{\rm
L}\rangle)$ is the local force. For the trailing partial, $\bar\sigma_{yz}$ enters with the opposite sign and the fault
energy is replaced by $\gchem-\gamma_{\rm L}$. A straight segment of length $L$ feels the line average of each force, and the variance of that
average defines the strength of a channel,
\begin{equation}
L\,\mathrm{Var}\!\left[\frac1L\int_0^L f\,\mathrm dy\right]\ \xrightarrow{\;L\gg\xi\;}\ 2\int_0^\infty C(y)\,\mathrm dy ,
\label{eq:lvar}
\end{equation}
Here $C(y)$ is the correlation of $f$ along the line and $\xi$ is its range. We use $L=80$\,\AA{} and
$s=6$\,\AA. At smaller $s$, the way the translation energy is distributed among atoms introduces noise into
the fault-energy map. Using $s=9$\,\AA{} gives the same conclusions (Supplementary Note~S3). On the same plane the two maps are nearly independent, with correlations of $-0.2$ to 0.43, so
they are separate channels rather than the first and higher orders of one expansion. In the random alloys and in equiatomic
CrCoNi the fault channel is the larger, 8--11 times the stress channel in random Ni70 and Ni80 and 2.3--3.4 times in CrCoNi
(Fig.~\ref{fig:pinning}a, b). From s2000 to s37000 both rise 2--3-fold with the order. In the Ni-rich alloys they diverge:
SRO raises the stress channels of the two partials 11--13-fold but leaves the fault channels at 0.4--0.65 (leading) and
0.9--1.4 (trailing) times those of the random alloy, so that their sum on the leading partial rises only 1.8- and
1.5-fold.

Because both channels rise together in the equiatomic series, the force that holds the trailing partial there cannot tell
them apart. From the glide thresholds, Eq.~(\ref{eq:law}) with $\Fslab\approx0$ gives
$f_{\rm T}=\tau_cb/2-(\gchem-\gamma)+R$, which in sustained glide rises from 11--17\,mJ\,m$^{-2}$ in s2000 to
32--40\,mJ\,m$^{-2}$ in s37000. We use the series to calibrate how the force grows with channel strength. Power-law fits give exponents
of 0.71--0.72 for each channel and for their sum (Supplementary Fig.~S8a--c).
The Ni-rich alloys distinguish the two channels because SRO strengthens one and weakens the other. Applied to the lone leading
partial, the calibration predicts that SRO raises the force from 7 and 5\,mJ\,m$^{-2}$ in random Ni70 and Ni80 to 40 and
30\,mJ\,m$^{-2}$ if the stress field sets it, lowers it from 12 and 10 to 9 and 5\,mJ\,m$^{-2}$ if the fault energy sets it,
and raises it from 11 and 9 to 17 and 12\,mJ\,m$^{-2}$ if their sum does. The coupled pairs show no rise. Their pinning per
partial, $(\tau_cb-\gchem)/2$, is 7--14\,mJ\,m$^{-2}$ in Ni70s30000 and 2--8\,mJ\,m$^{-2}$ in Ni80s30000, against
6--12\,mJ\,m$^{-2}$ in random Ni70 and at most 12\,mJ\,m$^{-2}$ in random Ni80. Because the forces on the two partials of a
pair could partly cancel, we also stopped the trailing partial with a band of frozen atoms just ahead of it and let the
leading partial glide alone at constant stress (Methods). The trailing partial stayed behind the band in all 22 runs. With
$R=5.3$\,mJ\,m$^{-2}$ the lone leading partial is held by 9--16\,mJ\,m$^{-2}$ in Ni70s30000 and 4--9\,mJ\,m$^{-2}$ in
Ni80s30000, like the 7--14 and 0--4\,mJ\,m$^{-2}$ of random Ni70 and Ni80, while the control s8000 gives
24--33\,mJ\,m$^{-2}$ (Fig.~\ref{fig:pinning}c; Supplementary Table~S3). These values depend on $R$. To remove it, we lowered the
stress on the stalled partial until it retreated: the forward and backward thresholds at the same site give
$(\tau_{\rm f}-\tau_{\rm b})b/4$, the mean of the forces that hold the partial against advancing and against retreating,
which is 7--14\,mJ\,m$^{-2}$ in Ni70s30000 against 7--12 in Ni70, and 5--10 in Ni80s30000 against 4--8 in Ni80
(Note~S4). Since the backward force cannot be negative, the forward force is at most twice this, 28 and 20\,mJ\,m$^{-2}$ in
the two SRO states. The stress channel alone predicts more than this bound, whereas the fault channel alone, at 9 and
5\,mJ\,m$^{-2}$, lies at or within the measured ranges, and the sum predicts somewhat more than they show. SRO thus raises the
misfit stress field of these alloys by an order of magnitude without measurably raising the pinning, and the stress field
alone does not set the force.

The stress field nevertheless acts on the partials. Where a pinned partial sticks out along the line, the bare stress field
of the same chemistry pushes it outward. In all six runs of s4000 and s8000 this correlation, 0.16--0.37, lies 1.3--3.1
standard deviations above that found with unrelated chemistry (Supplementary Fig.~S8d). The stalled configurations of the lone leading partial allow us to evaluate both forces directly along the line.
Along a periodic line the line tension integrates to zero, so a stalled line obeys
$\tau b/2+\Fslab-\gamma=R-\langle X\rangle$, with $\langle X\rangle$ the local force averaged along the line. For the 11
stalls of at least 100\,ps on chemistry that matches the maps atom by atom, both maps resist on the stalled lines compared
with the same lines placed on unrelated chemistry (combined $z=-3.7$ for the stress and $-2.7$ for the fault energy), and the
mean force left over falls from 16.4\,mJ\,m$^{-2}$ without the channels to 10.6 with the stress field, 12.4 with the fault
energy and 6.5\,mJ\,m$^{-2}$ with both, close to $R$ at rest (Fig.~\ref{fig:pinning}d). On these lines the stress field
resists at least as much as the fault energy, so it is not negligible, although a scatter of 9\,mJ\,m$^{-2}$ from stall to
stall leaves the relative weight of the two undetermined. The strength of the stress field alone does not predict pinning across compositions. In the equiatomic series,
the stress and fault-energy channels grow together, so the stress channel appears to predict the pinning force.
In the Ni-rich alloys, SRO raises the strength of the stress channel by an order of magnitude and weakens the
fault channel, with no corresponding increase in pinning. The
pinning follows the total local force, of which the fault energy is the larger part in the random alloys and in CrCoNi,
consistent with the dominance reported for NiCoCr~\cite{li2023local}, and which in the Ni-rich alloys rises only
1.5--1.8-fold under SRO. A stronger misfit stress field, the quantity through which elastic models predict how SRO changes
pinning~\cite{rodney2025elastic}, is therefore insufficient on its own to infer stronger pinning.

\section{Discussion}

For a dissociated dislocation, SRO sets the energy cost $\gchem$ of shearing the order. How the partials share that
cost depends on $\gchem$ relative to $2\gamma$. When the cost of shearing the order is large relative to the
stacking-fault energy, the leading partial advances ahead and the trailing partial controls glide. The resulting
stress exceeds Fisher's estimate by $(\gchem-2\gamma-2R)/b$. When the relative cost is small, the partials glide
together at Fisher's stress and the trailing partial widens the gliding ribbon. Strengthening models that treat the dislocation as one
object~\cite{fisher1954strength,flinn1958solute,antillon2020chemical,nag2024solute} therefore hold on the coupled branch but
underestimate the decoupled one, by a factor of 1.1--3.2 in our equiatomic states. The criterion needs only two planar
energies, which first-principles calculations or any interatomic potential can supply. The SRO states of CrCoNi studied by Li
et al.~\cite{li2023local}, with $\gamma_{\rm APB}=72$--101\,mJ\,m$^{-2}$ ($\gchem$ in our notation) and
$\gamma=19$--39\,mJ\,m$^{-2}$, also satisfy $\gchem>2\gamma$ by a wide margin, consistent with the leading partial unpinning
first in their simulations. In general, alloys whose stacking-fault energy is low compared with the energy of their order,
like equiatomic CrCoNi, should glide decoupled, and those whose order raises $\gamma$ as fast as $\gchem$, like the Ni-rich
alloys here, coupled, with a margin that depends on the degree of order as well as on the composition.

Measured stacking-fault energies indicate which branch may apply to CrCoNi. The reported values, $18\pm4$~\cite{liu2018stacking} and
$22\pm4$\,mJ\,m$^{-2}$~\cite{laplanche2017reasons}, are reached in our series near s8000 ($\gamma=22$\,mJ\,m$^{-2}$ at 300\,K),
where $\gchem-2(\gamma+R)=36$\,mJ\,m$^{-2}$, well inside the decoupled branch. The potential places random CrCoNi at
$\gamma=-46$\,mJ\,m$^{-2}$, within the range of first-principles values, and SRO raises it into the measured
range~\cite{wu2026crconi}. SRO has also been reported to be ubiquitous in CrCoNi-based alloys and insensitive to the cooling
rate and annealing~\cite{han2024ubiquitous}. If quenched and aged samples both carry order of this degree, both lie on the
decoupled branch, which may be why ageing changes the yield stress of CrCoNi little~\cite{li2023evolution} and why quenched and
aged Cr$_{40}$Co$_{30}$Ni$_{30}$ have similar tensile responses~\cite{andreoli2026chemical}.
The companion line-model study~\cite{makinen2026companion} instead adds the SRO-induced changes to the measured stacking-fault energy, which places CrCoNi on the coupled branch. The two readings differ in whether SRO accounts for the gap between computed and measured stacking-fault energies, as our potential suggests~\cite{wu2026crconi}. The branch of real CrCoNi rests on that question.

On the decoupled branch the mean cost of glide hardly depends on the degree of order, since $\gchem-\gamma$ stays between 63
and 70\,mJ\,m$^{-2}$ from s2000 to s37000. Increasing order strengthens pinning of the trailing partial, raising the stress for the onset of glide from 0.5 to 0.7\,GPa between s2000 and s37000 and that for sustained glide from 0.6 to 0.8\,GPa. SRO has its largest effect between escape of the leading partial and depinning of the trailing partial. The leading
partial runs ahead and leaves a wide fault behind it, which favours the planar slip seen in ordered CrCoNi~\cite{zhang2020short}
and proposed for alloys with SRO~\cite{gerold1989origin}. Subsequent dislocations on the same plane glide through a region where the order has already been sheared. Experiments that compare ordered and disordered CrCoNi~\cite{zhang2020short,li2023evolution} should
therefore see the stress at which glide starts rise with order mainly through the pinning of the trailing partial, together
with large changes in how slip localises.

After accounting for slab screening, the widths at rest reveal no SRO-specific force. Screening is strongest
for wide ribbons at low $\gamma$, so it can mimic a force that decreases with order. The width converges only
for $h\gtrsim5W_\infty$. The force $\gamma+R$ provides a thickness-independent basis for comparisons across slabs.
The residual force $R$ is associated with chemical disorder, and its microscopic origin remains open.
It is known only to $\pm4.7$\,mJ\,m$^{-2}$, but this spread moves the predicted decoupled thresholds by less than
0.04\,GPa and leaves the predicted branch of every state unchanged (Fig.~\ref{fig:criterion}b).

Pinning follows the total local force. Fluctuations in the local fault energy are the larger contribution
in random alloys and in CrCoNi, and the misfit stress field also acts on the pinned lines. SRO strengthens
this field 2--3-fold in CrCoNi and by an order of magnitude in the Ni-rich alloys. The pinning force in the
Ni-rich alloys remains unchanged within the measurements. With one glide plane per state, the relative contributions of the two channels remain undetermined.
The calibration describes the equiatomic series over the fitted range (Supplementary Note~S3). We infer the
pinning contribution to the decoupled thresholds from the glide measurements. 
Predicting it without fitting requires feeding the two measured maps into line models of two coupled partials in a random force field~\cite{vaid2022pinning,proville2010atomic,alava2026internal} or into elastic models of SRO strengthening~\cite{rodney2025elastic}. The line model of Ref.~\cite{makinen2026companion} already includes $\gamma_{\rm chem}$ acting on the trailing partial and fault-energy fluctuations beside the misfit stresses, so the maps measured here can serve as its direct input.

Our SRO states are snapshots along a single Monte Carlo run at 300\,K. An annealed alloy can be placed on the map
in Fig.~\ref{fig:criterion}b using its planar energies. The snapshots do not establish a correspondence with
equilibrium states at specific annealing temperatures. Each threshold measures the stress at which one dislocation
starts to shear pristine order within a few hundred picoseconds. This time window allows less thermal activation
than an experiment. The criterion compares mean forces and is independent of this time scale, whereas the pinning contribution to the
thresholds depends on it.
The threshold describes single-dislocation glide. Its closest experimental counterpart is the critical resolved shear stress of single crystals~\cite{li2023evolution}. In polycrystals, grain boundaries also interact with the order. They amplify it over several nanometres into the grains~\cite{geiger2026grain}, and in atomistic CrCoNi polycrystals SRO raises the maximum strength, shifts it to smaller grain sizes~\cite{cao2022local} and delays the onset of boundary-mediated plasticity~\cite{yang2026chemical}.
Within these limits, the two planar energies identify the two regimes of SRO
strengthening and suggest a route for alloy design. Lowering $\gamma$ relative to $\gchem$ moves an alloy onto
the decoupled branch, raising the stress for full glide while allowing the leading partials to advance ahead.

\section{Methods}

\subsection*{Potential, short-range order and planar energies}

We used the NEP for the Cr--Co--Ni system~\cite{wu2026crconi}, trained on spin-polarised DFT data across the
composition space. We ran all simulations with LAMMPS~\cite{lammps} at a time step of 1\,fs and built and analysed
the structures with MDAPY~2.2~\cite{mdapy}. In the dislocation runs, a Langevin thermostat with 1\,ps damping
controlled the temperature, and an NPH barostat controlled the in-plane box lengths at zero pressure. For the
Monte Carlo runs and the planar-energy calculations at 300\,K, we used a Nos\'e--Hoover NPT ensemble with
0.1\,ps damping. The SRO states were generated by hybrid MD/MC in the full simulation cell
(322\,$\times$\,93\,$\times$\,37 unit cells along $[1\bar10]$, $[11\bar2]$ and $[111]$, 6.6 million atoms), periodic in all
directions, at 300\,K and zero pressure. Every 100 MD steps, a Monte Carlo cycle evaluated the exact energy change
for about $5\times10^5$ swaps of unlike atoms in parallel batches of non-overlapping trials~\cite{sadigh2012scalable}.
Swaps were accepted according to the Metropolis criterion. By step 37{,}000, 30 swaps per atom had been evaluated
and 2.5 per atom accepted. The Ni-rich runs
started from the random cells of the same composition, and first-shell Warren--Cowley parameters were computed with MDAPY.

We computed planar energies for 60\,\AA{} slabs cut around the glide plane with the same chemical configuration.
The slabs were periodic in-plane and bounded by free \{111\} surfaces. Let $E(\mathbf d)$ denote the slab energy after
shifting the upper half by $\mathbf d$ and relaxing it with FIRE~\cite{bitzek2006structural}. The planar energies are
\begin{equation}
\begin{aligned}
\gamma&=\frac{E(\mathbf b_{\rm s})-E(\mathbf 0)}{A},\\
\gchem&=\frac{E(\mathbf b)-E(\mathbf 0)}{A},
\end{aligned}
\label{eq:energies}
\end{equation}
where $A$ is the slab area, $\mathbf b_{\rm s}$ a Shockley partial vector ($a/\sqrt6$ along $[11\bar2]$) and $\mathbf b$ the full
Burgers vector ($a/\sqrt2$ along $[1\bar10]$). These expressions give the relaxed values at 0\,K. We report both
energies at 300\,K, using the difference between the mean potential energies of the shifted and unshifted slab
divided by the area. The NPT runs include 10\,ps of equilibration followed by a 25\,ps average. At 300\,K, $\gamma$ is 0.9--4.5\,mJ\,m$^{-2}$ higher than at 0\,K, while
$\gchem$ changes by at most 1.1\,mJ\,m$^{-2}$.

\subsection*{Dislocation cells, partial positions and the slab force}

We inserted an edge dislocation with line direction $[11\bar2]$ at the mid-plane of slabs with free (111) surfaces.
We removed one period from the upper half and strained that half over a 100\,\AA{} wide window around the
insertion point $x_0$. The chemical configuration remains in registry across the plane outside the dislocation
(Supplementary Note~S2). The cell dimensions were $L_x=802$\,\AA{} (1604\,\AA{} for the long cells), $L_y=401$\,\AA{} and
$2h=226$, 452 or 904\,\AA. The three slab thicknesses correspond to 6.6, 13.3 and 26.6 million atoms, respectively.
The long cells contain 13.3 million atoms. The long-line control uses $L_y=803$\,\AA. We constructed thicker
cells by repeating the Monte Carlo configuration along $z$, preserving the atoms on the glide plane of the thin cell. To select other glide planes, we shifted the chemical configuration by
6, 12 or 18 \{111\} layers. Each cell was relaxed with FIRE and then for 100--250\,ps at 300\,K. To locate the partials, the atoms
within 3.5\,\AA{} of the glide plane were classified by common-neighbour analysis~\cite{mdapy} and the hcp atoms were binned into 46 rows (8.7\,\AA) along the line. The ends of the largest cluster with gaps below 15\,\AA{} locate the two partials in each row.
We averaged their separation over the rows and over the final 40\,ps. To compute $\Fslab(W;h)$, we used
anisotropic elasticity with the NEP elastic constants of the random alloy at each composition. We computed
the traction of a partial in a slab of thickness $2h$ with traction-free surfaces using a Fourier transform along
$x$ and Stroh propagation across the slab~\cite{stroh1958dislocations}. We summed over the periodic copies
$n=-12$ to 12 along $x$ (Supplementary Note~S1).

\subsection*{Width windows and glide runs}

To measure the windows at rest, we applied an Escaig stress $\sigma_{yz}$ to the relaxed configuration. This
stress acts on the opposite screw components of the partials and changes only the width~\cite{escaig1968sur}.
We raised it in steps of 0.025\,GPa every 2\,ps until the width had increased by 42\,\AA{} in the thicker slabs
(58\,\AA{} for s4000) and by 30\,\AA{} in the thin slab, then removed it. We evolved the cell for about 300\,ps
(570\,ps for s4000 in the thick slab) with a Langevin damping time of 5\,ps to damp the slab's thickness-shear mode. During the decay of this mode, shear stored in the slab continues to open the ribbon. In the thicker
slabs, the ribbon opens for a further 6--18\,ps and reaches 127--270\,\AA. In the thin slab, it opens by at most
14\,\AA{} within 4\,ps. The ribbon then closes, approaching $W_{\rm hi}$ from above in every case. We take
$W_{\rm lo}$ as the relaxed width and $W_{\rm hi}$ as the mean over the final 40\,ps after release. Equation~(\ref{eq:window})
gives $f$ and $\gamma+R$. We simulated pure Ni in a thin slab with $L_y=52$\,\AA{} (0.86 million atoms, 6 rows).
We held the slab at a series of Escaig stresses and averaged the width over the final 20\,ps at each stress.
The planar energy at 300\,K is the mean over four seeds, each averaged over 40\,ps.

To drive glide, we applied opposite tractions to 4\,\AA{} layers at the two surfaces. We reached the target
resolved shear stress in 10\,ps and held it for 300\,ps (500\,ps in some runs). The thermostat acted only beyond
30\,\AA{} from the glide plane. We report the measured slab stress, $\tau=-\langle\sigma_{xz}\rangle L_z/2h$, with $\langle\sigma_{xz}\rangle$ the
average over the cell of height $L_z$ (slab plus vacuum). For runs without a band, we average over the final 90\%
of the run. For runs with a band, the average starts when the leading partial reaches the band, with a minimum
start time of 30\,ps. For the lone leading partial, the average starts after 30\,ps in forward runs and 10\,ps
after the stress reduction ends in retreat runs. For coupled states and random alloys, we tracked the pair centre relative to $x_0$ until the leading partial
came within 200\,\AA{} of the trailing partial's periodic image. We classify a run as gliding if the centre
is more than 20\,\AA{} beyond $x_0$ and advanced at least 30\,\AA{} per 100\,ps over the final 100\,ps. After
at least 100\,ps, a run is classified as staying if the centre advanced less than 15\,\AA{} in its final 100\,ps.
All other runs are classified as undecided.
In the decoupled states the leading partial was stopped by a band of atoms held fixed ($|x-x_{\rm b}|<4$\,\AA, $|z-z_0|<6$\,\AA,
across the whole line) half a cell ahead of the trailing partial, where the pushes of the leading partial and of its periodic
image cancel, and the stress was held for 800\,ps. The trailing partial leaves $x_0$ when it passes $x_0+60$\,\AA, and in the
160\,nm cells it glides on when it passes $x_0+300$\,\AA{} or keeps advancing (30\,\AA{} in the last 100\,ps); up to there the
stopped leading partial pushes it back by at most 0.03\,GPa (unscreened elasticity). In the 80\,nm cells, where the leading
partial stops only 390\,\AA{} ahead and pushes back by 0.04\,GPa after 100\,\AA{} of advance, only leaving $x_0$ is judged, and a
run in which the leading partial was held short of the band by an obstacle (s37000, 80\,nm) gives no lower bound. Runs without
the band were judged only until $W=L_x/2$: the trailing partial leaves $x_0$ there when it is more than 60\,\AA{} past $x_0$ and
moves at 0.3\,\AA\,ps$^{-1}$ or more over the last 50\,ps, and stays when it moves at less than 0.15\,\AA\,ps$^{-1}$ after resting
for at least 50\,ps. The stress on the parked trailing partial was measured from the per-atom virial of the atoms within
15\,\AA{} of the glide plane, in 20\,\AA{} bins along $x$ every 0.1\,ps (Note~S2).

\subsection*{Disorder maps, the lone leading partial and stalled lines}

For each state, we relaxed the defect-free crystal with the same chemical configuration at 0\,K. For the two
\{111\} layers on either side of the glide plane used in the dislocation runs, we divided the per-atom virials
by the atomic volume to obtain the stresses. We used the same slabs as in the planar-energy calculations to
obtain local fault energies. We recorded the energies of atoms within 15\,\AA{} of the plane in the relaxed
perfect crystal and after shifting by the leading partial's Burgers vector and by $\mathbf b$ and relaxing
at 0\,K. Smoothing the energy differences with Eq.~(\ref{eq:smooth}) gives $\gamma_{\rm L}(x,y)$ and
$\gchem(x,y)$. The difference between these maps gives the trailing partial's fault energy. Both maps are evaluated on a 0.6\,\AA{} grid. The
Peach--Koehler forces~\cite{peach1950forces} of the stress field on the two partials are
$b_p(\bar\sigma_{xz}\cos30^\circ\pm\bar\sigma_{yz}\sin30^\circ)$, and a pair is compared through the mean per partial, with
the partials a distance $W$ apart.

To isolate the leading partial, we stopped the trailing partial with a band of fixed atoms
($|x-x_{\rm b}|<4$\,\AA, $|z-z_0|<6$\,\AA) inside the relaxed ribbon, just ahead of the trailing partial.
In the 80\,nm cells, we held the stress for 600\,ps or until $W>500$\,\AA. The leading partial is held when it has stopped for at least 100\,ps (advance below 5\,\AA) at the end of the run,
with $f_{\rm L}\ge\tau b/2+\Fslab(W)-\gamma-R$, and leaves when $W$ exceeds 450\,\AA, with $f_{\rm L}$ at most the same expression
at $\Fslab\to0$; the closest row of the trailing partial stayed 1.8--5.9\,\AA{} behind the band. For the retreat, the run in
which the partial was stalled at the highest stress was restarted at 600\,ps with the same band, the stress lowered over 30\,ps
(two periods of the thickness-shear mode of the slab) to one of four or five values up to the stalling stress, and held for 300\,ps (21 runs). The
partial retreats when it ends more than 20\,\AA{} behind its start, and holds when it ends within 20\,\AA{} and has stopped for
at least 100\,ps; these readings were fixed before the runs. With $\tau_{\rm f}$ between the stress at which the partial stalled
at the site and the lowest stress that passed it, and $\tau_{\rm b}$ between the highest stress at which it retreats and the
lowest at which it holds, the forward pinning $f_{\rm fw}$ is bounded by $\tau_{\rm f}b/2+\Fslab-\gamma-R$ and the backward
pinning $f_{\rm bw}$ by $\gamma+R-\tau_{\rm b}b/2-\Fslab$. Their sum gives $(f_{\rm fw}+f_{\rm bw})/2=(\tau_{\rm f}-\tau_{\rm b})b/4$
without $\gamma$ or $R$, and if $f_{\rm fw}=f_{\rm bw}$ their difference gives $R=(\tau_{\rm f}+\tau_{\rm b})b/4+\Fslab-\gamma$
(Note~S4). Two of the forward stalls ended later (Ni70 at 0.32\,GPa after 400\,ps, Ni80 at 0.45\,GPa after
500\,ps), so the thresholds hold for the few hundred picoseconds of the runs. For stalled lines, we mapped the row positions onto the defect-free crystal, which matches their chemical
configuration atom by atom (types 99.9--100\%), and sampled the maps along the line. For the null distribution,
we shifted the same line shape by random distances along $y$ and by more than 40\,\AA{} along $x$.

\section*{Data availability}

The NEP-CrCoNi potential is available at \url{https://github.com/mushroomfire/NEP-CrCoNi}.

\section*{Code availability}

The LAMMPS source code is available at \url{https://github.com/lammps/lammps}.

The MDAPY source code is available at \url{https://github.com/mushroomfire/mdapy}.

\begin{acknowledgments}
Y.-C.~W., T.~M. and M.~A. acknowledge the support from FinnCERES flagship (grant no.~151830423), 
Business Finland (grant nos.~211835, 211909, and 211989), the Research Council of Finland (grant no.~13361245), 
and the Future Makers program. M.~A. acknowledges support from the Academy of Finland Center of Excellence program 
(program nos. 278367 and 317464), as well as the Finnish Cultural Foundation.
T.~M. acknowledges support from the Research Council of Finland (grant no.~130265). 
A.~E. acknowledges support from the European Union Horizon 2020 research and innovation program under Grant Agreement 
No.~857470, from the European Regional Development Fund under the Foundation for Polish Science International 
Research Agenda PLUS program (Grant No.~MAB PLUS/2018/8), and from the initiative of the Ministry of Science and 
Higher Education ``Support for the activities of Centers of Excellence established in Poland under the 
Horizon 2020 program'' (Agreement No.~MEiN/2023/DIR/3795).
The authors acknowledge the computational resources provided by the Aalto University School of Science ``Science-IT'' 
project, CSC (Finland) \textit{via} the project 2015437, as well as Finnish LUMI Extreme Scale Access project 462001507.
\end{acknowledgments}

\section*{Author contributions}

Y.-C.W. performed the simulations, analysed the data, visualised the results and contributed to writing the
manuscript. T.M. and A.E. contributed to developing the theoretical framework, analysing the data and results,
and preparing the manuscript. M.A. conceived and supervised the project and contributed to manuscript preparation. All authors reviewed and approved the final manuscript.

\section*{Competing interests}
The authors declare no competing interests.

\bibliographystyle{naturemag}
\bibliography{refs}

\end{document}


\title{Supplementary Information for\\
``When short-range order decouples partial dislocations''}

\author{Yong-Chao Wu}
\email{Corresponding author: yongchao.wu@aalto.fi}
\affiliation{Aalto University, Department of Applied Physics, PO Box 11000, 00076 Aalto, Espoo, Finland}
\author{Tero M\"{a}kinen}
\email{Corresponding author: tero.j.makinen@aalto.fi}
\affiliation{Aalto University, Department of Applied Physics, PO Box 11000, 00076 Aalto, Espoo, Finland}
\author{Amin Esfandiarpour}
\affiliation{NOMATEN Centre of Excellence, National Centre for Nuclear Research, A. Soltana 7 St., 05-400 Otwock, Poland}
\author{Mikko Alava}
\affiliation{Aalto University, Department of Applied Physics, PO Box 11000, 00076 Aalto, Espoo, Finland}

\date{\today}
\maketitle

\section*{Note S1: Screening of the partials' interaction by the slab}

We first derive the interaction in an infinite crystal, then calculate how the slab's free surfaces modify it.
Equation~(5) of the main text gives the resulting force $\Fslab(W;h)$ and screening function $\varphi$. Bold lower-case
and upper-case symbols denote vectors and matrices, respectively. The normalised axes are $x_1=[1\bar10]$ along
the glide direction, $x_2=[111]$ normal to the glide plane and $x_3=[\bar1\bar12]$ along the dislocation line.
In this frame, the Burgers vectors of the two Shockley partials, $\mathbf b_1=\tfrac a6[2\bar1\bar1]$ and
$\mathbf b_2=\tfrac a6[1\bar21]$, have components
\begin{equation}
\mathbf b_1=\left(\frac b2,\;0,\;-\frac{b}{2\sqrt3}\right),\qquad
\mathbf b_2=\left(\frac b2,\;0,\;+\frac{b}{2\sqrt3}\right),
\label{eq:S1b}
\end{equation}
Here $b=a/\sqrt2$ is the magnitude of the full Burgers vector and $b_p=a/\sqrt6=b/\sqrt3$ is the magnitude of each
partial's Burgers vector. The equal edge components along $x_1$ repel one another, and the opposite screw components
along $x_3$ attract.

\textit{Infinite crystal.} Consider a straight dislocation at $x_1=0$ in an isotropic medium with shear modulus $\mu$
and Poisson ratio $\nu$. Its edge and screw components, $b_{\rm e}$ and $b_{\rm s}$, produce the following shear
stresses on the glide plane at a distance $x$~\cite{hirth1982theory}
\begin{equation}
\sigma_{12}(x)=\frac{\mu\,b_{\rm e}}{2\pi(1-\nu)\,x},\qquad
\sigma_{23}(x)=\frac{\mu\,b_{\rm s}}{2\pi\,x}.
\label{eq:S1sigma}
\end{equation}
Only these stress components contribute to glide. The Peach--Koehler glide force per unit length on the second
partial at $x=W$ is $b_{2,1}\sigma_{12}(W)+b_{2,3}\sigma_{23}(W)$. Substituting the Burgers-vector components
from Eq.~(\ref{eq:S1b}) gives
\begin{align}
F(W)&=\frac1W\left[\frac{\mu}{2\pi(1-\nu)}\left(\frac b2\right)^2-\frac{\mu}{2\pi}\left(\frac{b}{2\sqrt3}\right)^2\right]
\nonumber\\
&=\frac{\mu b_p^2}{8\pi}\,\frac{2+\nu}{1-\nu}\cdot\frac1W\;\equiv\;\frac KW .
\label{eq:S1K}
\end{align}
The first term in brackets gives the repulsion between the edge components, and the second gives the attraction
between the screw components. Using the Voigt averages of the NEP elastic constants of CrCoNi, $\mu=106.7$\,GPa and
$\nu=0.295$, these terms contribute 3741 and $-879$\,mJ\,m$^{-2}$\,\AA{}, respectively, yielding
$K=2862$\,mJ\,m$^{-2}$\,\AA{} (1\,GPa\,\AA${}=100$\,mJ\,m$^{-2}$). The anisotropic calculation below gives
$K=2763$\,mJ\,m$^{-2}$\,\AA, a reduction of 3.5\%, with edge and screw contributions of 3503 and
$-740$\,mJ\,m$^{-2}$\,\AA{}, respectively. Linear elasticity has no intrinsic length scale, so the force in the
infinite crystal varies as $1/W$. The distance $h$ from the glide plane to each free surface supplies an additional
length scale. The force in the slab therefore takes the form $K/W$ multiplied by a function of $W/h$, as in
Eq.~(5) of the main text.

\textit{Screening by free surfaces.} We decompose the slip $\mathbf U(x_1)$ across the glide plane into Fourier modes.
The slip is the displacement of the upper side of the plane relative to the lower side. A partial at $x_1=0$
introduces a step in $\mathbf U$ equal to its Burgers vector. A mode $\mathbf U e^{ikx_1}$ of wavelength $2\pi/k$
strains the crystal over a distance of order $1/k$ from the glide plane. Its traction on the glide plane,
$\mathbf t=\bm\sigma\cdot\mathbf e_2$, is the force per unit area on a plane of constant $x_2$ and is proportional
to the slip amplitude,
\begin{equation}
\mathbf t=ik\,\mathbf H(s)\,\mathbf U,\qquad s=kh.
\label{eq:S1H}
\end{equation}
The $3\times3$ matrix $\mathbf H$ describes the stiffness of the glide plane for this mode. It depends on $k$ and $h$
only through $s=kh$. For $s\gg1$, the strain decays before reaching the free surfaces, and $\mathbf H$ approaches
its infinite-crystal value $\mathbf H_\infty$. For $s\ll1$, the two halves of the slab can slide almost rigidly
relative to one another. In the limit of uniform slip there is no elastic resistance, so $\mathbf H\to0$.
A partial contains modes of all wavelengths, and modes with $k\approx1/W$ make the largest contribution to its
force at a distance $W$. The interaction therefore approaches the infinite-crystal result for $W\ll h$ and is
screened by the free surfaces for $W\gtrsim h$.

\textit{Screw component in an isotropic slab.} The displacement $u_3=f(x_2)\,e^{ikx_1}$ obeys $\nabla^2u_3=0$,
which gives $f''=k^2f$. By antisymmetry about the glide plane, we need only solve for the upper half of the slab,
$0<x_2<h$. The traction vanishes at the free surface, so $\sigma_{23}=\mu\,\partial u_3/\partial x_2=0$ at
$x_2=h$. At the glide plane the displacement equals half the slip, $f(0)=U/2$. The solution is
\begin{equation}
f(x_2)=\frac U2\,\frac{\cosh k(h-x_2)}{\cosh kh},
\label{eq:S1f}
\end{equation}
and the traction on the glide plane is the restoring stress
\begin{equation}
t_3=\mu f'(0)=-\frac{\mu k}{2}\tanh(kh)\,U .
\label{eq:S1t3}
\end{equation}
In the infinite-crystal limit $h\to\infty$, the factor $\tanh(kh)$ tends to 1. The ratio of the slab stiffness to
the infinite-crystal stiffness for each mode is therefore
\begin{equation}
\frac{H(s)}{H_\infty}=\tanh s .
\label{eq:S1tanh}
\end{equation}
A step of height $b_{\rm s}$ has Fourier amplitudes proportional to $b_{\rm s}/k$, so the $1/k$ cancels the factor
of $k$ in Eq.~(\ref{eq:S1t3}). In an infinite crystal, the resulting integral
$\int_0^\infty\sin(kx)\,\mathrm dk=1/x$ recovers the $1/x$ dependence in Eq.~(\ref{eq:S1sigma}). Here and below,
we evaluate such integrals with a convergence factor $e^{-\epsilon k}$, $\epsilon\to0$. In the slab, the factor
$\tanh(kh)$ weights each mode, giving the stress at a distance $x>0$ from the step as
\begin{align}
\sigma_{23}(x)&=\frac{\mu b_{\rm s}}{2\pi}\int_0^\infty\tanh(kh)\,\sin(kx)\,\mathrm dk\nonumber\\
&=\frac{\mu b_{\rm s}}{2\pi x}\cdot\frac{\pi x/2h}{\sinh(\pi x/2h)} .
\label{eq:S1screw}
\end{align}
The free surfaces cause the stress to decay as $e^{-\pi x/2h}$ beyond $x\approx h$. The method of images gives the
same result. Screw dislocations of sign $(-1)^n$ placed at $x_2=2nh$ satisfy the traction-free conditions at $\pm h$.
Their combined stress on the glide plane is
\begin{equation}
\sigma_{23}(x)=\frac{\mu b_{\rm s}}{2\pi}\sum_{n=-\infty}^{\infty}(-1)^n\frac{x}{x^2+(2nh)^2},
\end{equation}
Using $\sum_n(-1)^n a/(a^2+n^2)=\pi/\sinh(\pi a)$ with $a=x/2h$ recovers Eq.~(\ref{eq:S1screw}).

\textit{Edge component in an isotropic slab.} For the edge component, we use an Airy stress function
$\Phi=f(x_2)\,e^{ikx_1}$, with
$\sigma_{11}=\partial^2\Phi/\partial x_2^2$, $\sigma_{22}=\partial^2\Phi/\partial x_1^2$ and
$\sigma_{12}=-\partial^2\Phi/\partial x_1\partial x_2$. With $y=kx_2$ and primes now denoting derivatives with respect to
$y$, the biharmonic equation gives
\begin{equation}
f=B\sinh y+C\,y\cosh y+D\,y\sinh y .
\end{equation}
Antisymmetry of the slip makes $\sigma_{22}=-k^2f$ odd in $x_2$. The normal stress therefore vanishes on the
glide plane, eliminating the $\cosh y$ term. The traction-free boundary condition,
$\sigma_{22}=\sigma_{12}=0$ or $f=f'=0$ at $y=s$, gives
\begin{equation}
B=\frac{s^2}{\Delta}\,D,\qquad C=-\frac{\sinh^2s}{\Delta}\,D,\qquad \Delta=\sinh s\cosh s-s .
\end{equation}
On the glide plane, $\sigma_{12}=-ik^2f'(0)=-ik^2(B+C)$. Because $\sigma_{22}=0$ on that plane, the
displacement is $u_1=(1-\nu)\sigma_{11}/(2\mu ik)$, with $\sigma_{11}=k^2f''(0)=2k^2D$. Setting
$u_1(0)=U/2$ gives the glide-plane traction
\begin{align}
t_1&=\frac{\mu k}{1-\nu}\,\frac{f'(0)}{f''(0)}\,U=\frac{\mu k}{1-\nu}\,\frac{s^2-\sinh^2s}{\sinh2s-2s}\,U\nonumber\\
&=-\frac{\mu k}{2(1-\nu)}\,\frac{\cosh2s-1-2s^2}{\sinh2s-2s}\,U ,
\end{align}
Comparing this traction with its infinite-crystal limit, as for Eq.~(\ref{eq:S1t3}), gives the stiffness ratio
\begin{equation}
\frac{H_{\rm e}(s)}{H_{{\rm e},\infty}}=\frac{\cosh2s-1-2s^2}{\sinh2s-2s} .
\label{eq:S1edge}
\end{equation}
This ratio is independent of $\nu$. At long wavelengths, the edge and screw stiffness ratios approach $s/2$
and $\tanh s\approx s$, respectively. The free surfaces therefore screen the edge interaction more strongly.

\textit{Anisotropic slab.} The Stroh formalism treats the three coupled displacement components in an anisotropic
crystal~\cite{stroh1958dislocations}. For a mode $e^{ikx_1}$, we assemble the displacement $\mathbf u$ and the traction
$\mathbf t$ on a plane of constant $x_2$ into the six-component state vector $\bm\xi=(\mathbf u,\mathbf t/ik)$.
The equilibrium equations $\partial_j\sigma_{ij}=0$, with $\sigma_{ij}=c_{ijkl}\,\partial_lu_k$, then reduce to a
first-order system in $x_2$,
\begin{equation}
\frac{\mathrm d\bm\xi}{\mathrm dx_2}=ik\,\mathbf N\bm\xi,\qquad
\mathbf N=\begin{pmatrix}-\mathbf T^{-1}\mathbf R^{\mathsf T}&\mathbf T^{-1}\\[2pt]
\mathbf R\mathbf T^{-1}\mathbf R^{\mathsf T}-\mathbf Q&-\mathbf R\mathbf T^{-1}\end{pmatrix},
\label{eq:S1N}
\end{equation}
where $Q_{ik}=c_{i1k1}$, $R_{ik}=c_{i1k2}$ and $T_{ik}=c_{i2k2}$ are formed from the cubic elastic constants in the
slab frame. Integrating the system from the glide plane to each free surface gives
\begin{equation}
\bm\xi(h)=\mathbf E\,\bm\xi(0^+),\qquad \bm\xi(-h)=\mathbf F\,\bm\xi(0^-),\qquad
\mathbf E=e^{is\mathbf N},\quad\mathbf F=e^{-is\mathbf N}.
\label{eq:S1EF}
\end{equation}
For the isotropic screw component, $\bm\xi=(u_3,\sigma_{23}/ik)$ and
$\mathbf N=\bigl(\begin{smallmatrix}0&1/\mu\\-\mu&0\end{smallmatrix}\bigr)$, so that $\mathbf N^2=-\mathbf 1$ and
$e^{is\mathbf N}=\mathbf 1\cosh s+i\mathbf N\sinh s$. The matrix exponential thus contains the hyperbolic
functions of Eq.~(\ref{eq:S1f}). Twelve scalar conditions determine the twelve components of $\bm\xi(0^\pm)$.
The traction vanishes at both free surfaces and is continuous across the glide plane, where the displacement jumps
by the slip $\mathbf U$,
\begin{align}
&\mathbf t(h)=\mathbf t(-h)=0,\nonumber\\
&\mathbf t(0^+)=\mathbf t(0^-)\equiv\mathbf t,\nonumber\\
&\mathbf u(0^+)-\mathbf u(0^-)=\mathbf U .
\end{align}
Writing $\mathbf E$ and $\mathbf F$ in $3\times3$ blocks, we use the lower block rows to impose zero traction at
the two free surfaces,
\begin{align}
&\mathbf E_{21}\,\mathbf u(0^+)+\mathbf E_{22}\,\mathbf t/ik=0,\nonumber\\
&\mathbf F_{21}\,\mathbf u(0^-)+\mathbf F_{22}\,\mathbf t/ik=0 .
\end{align}
Solving for the displacements on either side of the glide plane and taking their difference gives
\begin{equation}
\mathbf U=\mathbf u(0^+)-\mathbf u(0^-)=\left(\mathbf F_{21}^{-1}\mathbf F_{22}-\mathbf E_{21}^{-1}\mathbf E_{22}\right)
\frac{\mathbf t}{ik},
\end{equation}
The stiffness in Eq.~(\ref{eq:S1H}) is therefore
\begin{equation}
\mathbf H(s)=\left(\mathbf F_{21}^{-1}\mathbf F_{22}-\mathbf E_{21}^{-1}\mathbf E_{22}\right)^{-1}.
\label{eq:S1Hs}
\end{equation}
For the isotropic screw component, this gives $H=(i\mu/2)\tanh s$ and recovers Eq.~(\ref{eq:S1t3}). We compute
the matrix exponential $e^{\pm is\mathbf N}$ using a Taylor series with scaling and squaring. This approach also
applies in the isotropic limit, where repeated eigenvalues prevent diagonalisation of $\mathbf N$. The same
degeneracy gives rise to the $y\cosh y$ and $y\sinh y$ terms in the edge solution.

\textit{Screening function.} The partial with Burgers vector $\mathbf b_1$ at $x_1=0$ introduces a step in the
slip. As for the isotropic screw component, the Fourier amplitudes of the step cancel the factor $ik$ in
Eq.~(\ref{eq:S1H}), so the traction contributed by each mode is proportional to $\mathbf H(kh)\,\mathbf b_1$.
Because $\mathbf N$ is real, $\mathbf F$ is the complex conjugate of $\mathbf E$, and
Eq.~(\ref{eq:S1Hs}) gives $\mathbf H^{-1}=(\mathbf E_{21}^{-1}\mathbf E_{22})^*-\mathbf E_{21}^{-1}\mathbf E_{22}$,
which is purely imaginary. The stiffness is therefore purely imaginary at every $s$, and we write
$\mathbf H(s)=i\,\mathbf L(s)$ with $\mathbf L(s)$ real and symmetric. A slip $\mathbf U\cos kx_1$ then produces the traction
$-k\,\mathbf L(kh)\,\mathbf U\cos kx_1$ on the glide plane, and for the isotropic screw component
$L=(\mu/2)\tanh s$. We separate the infinite-crystal contribution $\mathbf L_\infty$, which is independent of $k$.
We use $\int_0^\infty e^{ikx}\,\mathrm dk=i/x$ for this contribution and substitute $k=s/h$ in the remainder.
Summing the modes gives the traction on the glide plane at a distance $x$ from the partial. We take the glide
force to be positive when it pushes the partials apart. With this convention,
\begin{equation}
\mathbf t(x)=\frac{\mathbf L_\infty\mathbf b_1}{\pi x}-\frac1{\pi h}\int_0^\infty
\left[\mathbf L_\infty-\mathbf L(s)\right]\mathbf b_1\,\sin\frac{sx}{h}\,\mathrm ds .
\label{eq:S1tx}
\end{equation}
The glide force on the second partial at $x=W$ is $\Fslab(W;h)=\mathbf b_2\cdot\mathbf t(W)$. Because
$\mathbf L$ is symmetric, $\mathbf b_2\cdot\mathbf L\,\mathbf b_1=\mathbf b_1\cdot\mathbf L\,\mathbf b_2$, so the force
does not depend on which partial leads. The first term gives the infinite-crystal force $K/W$, with
\begin{equation}
K=\frac{\mathbf b_2\cdot\mathbf L_\infty\mathbf b_1}{\pi}=2763\ \mathrm{mJ\,m^{-2}}\,\text{\AA}
\end{equation}
for the NEP elastic constants of CrCoNi ($C_{11}=296.0$, $C_{12}=189.5$ and $C_{44}=142.3$\,GPa).
The isotropic limit recovers Eq.~(\ref{eq:S1K}). The second term accounts for screening by the free surfaces.
Writing $\Fslab=(K/W)\,\varphi(W/h)$, as in Eq.~(5) of the main text, gives
\begin{equation}
\varphi(u)=1-\frac{u}{\pi K}\int_0^\infty\mathbf b_2\cdot\left[\mathbf L_\infty-\mathbf L(s)\right]\mathbf b_1
\,\sin(su)\,\mathrm ds,\qquad u=\frac Wh .
\label{eq:S1phi}
\end{equation}
Because $\mathbf L$ depends on $k$ and $h$ only through $s=kh$, the screening function depends on the geometry only
through $u=W/h$. For the isotropic screw component it reduces to $\varphi=(\pi u/2)/\sinh(\pi u/2)$, as in
Eq.~(\ref{eq:S1screw}). For CrCoNi, $\varphi=0.94$, 0.88, 0.71, 0.28 and 0.04 at $u=0.2$, 0.3, 0.5, 1 and 1.5,
respectively. For $u\lesssim0.3$, it is close to the small-$u$ form $1-1.5\,u^2$. The net interaction is screened
more strongly than either component alone. The edge and screw components have $\varphi(1)=0.37$ and 0.72,
respectively. The free surfaces suppress the edge repulsion faster than the screw attraction, so $\varphi$ becomes
slightly negative beyond $u\approx1.7$. The magnitude of this weak attraction is at most 4\% of $K/W$ and below
0.5\,mJ\,m$^{-2}$ in the thin slab.

\textit{Numerical evaluation and checks.} We evaluate $\mathbf H(s)$ at 8001 values of $s$ from $10^{-4}$ to 14.
At the upper endpoint, $\mathbf b_2\cdot\mathbf H\mathbf b_1$ is within $10^{-5}$ of its limiting value, so we take
$\mathbf H_\infty=\mathbf H(14)$. To evaluate Eq.~(\ref{eq:S1phi}), we interpolate the screening kernel
$\mathbf b_2\cdot[\mathbf L_\infty-\mathbf L(s)]\,\mathbf b_1$ linearly between grid points and integrate it against
$\sin(su)$ exactly on each interval. This treats the rapid oscillations of $\sin(su)$ at large $u$ exactly for the
interpolated kernel. For isotropic elastic constants
($\mu=106.7$\,GPa, $\nu=0.295$), the calculation reproduces Eqs.~(\ref{eq:S1tanh}) and (\ref{eq:S1edge}) to five
digits, Eq.~(\ref{eq:S1screw}) to four digits, and the value of $K$ in Eq.~(\ref{eq:S1K}). The cells have period
$L_x$ along $x_1$, so we include the force exerted on the second partial by the periodic images of the first at $nL_x$,
\begin{equation}
\Fslab(W;h)=\sum_{n=-12}^{12}\frac{K}{W-nL_x}\,\varphi\!\left(\frac{W-nL_x}{h}\right).
\label{eq:S1images}
\end{equation}
The images change $\Fslab$ by less than 0.01\,mJ\,m$^{-2}$ in the thin slab ($h=113$\,\AA) and by at most
0.5\,mJ\,m$^{-2}$ at $W\le200$\,\AA{} in the thick slab ($h=452$\,\AA, $L_x=802$\,\AA).

\textit{Force balance and ribbon width.} At rest, the ribbon satisfies $\Fslab(W;h)=\gamma+R\pm f$, as in Eq.~(4)
of the main text. Wherever $\Fslab$ is positive, it decreases monotonically with $W$. For $\gamma+R>0$, this gives
a unique solution to the force balance
\begin{equation}
\Fslab(W;h)=\gamma+R
\label{eq:S1root}
\end{equation}
To bracket the root, we evaluate $\Fslab-\gamma-R$ at 80 logarithmically spaced widths from 5\,\AA{} to $0.45L_x$.
We then bisect the sign-changing interval until its width is less than $10^{-6}$\,\AA. For s8000, the window at
$h=452$\,\AA{} gives $\gamma+R=29.3$\,mJ\,m$^{-2}$. Using this value at $h=113$\,\AA{} gives a root of
$W=62.3$\,\AA. The measured width is 60.3\,\AA. The roots give the curves in Fig.~2b of the main text, where
$h$ varies at fixed $\gamma+R$, and in Fig.~2c, where $\gamma$ varies at fixed $R$ and $h=113$\,\AA.
In the thin slab, the elastic attraction at large $W$ has a magnitude below 0.5\,mJ\,m$^{-2}$. For s500 and
s1000, substituting the common $R=5.3$\,mJ\,m$^{-2}$ puts $\gamma+R$ below the minimum of $\Fslab$, so
Eq.~(\ref{eq:S1root}) has no root. Evaluating $\Fslab(W;h)$ at measured widths gives the forces used to obtain
the windows in Eq.~(6) and the values of $R$ in Fig.~2d of the main text. The root approaches the infinite-crystal
width $W_\infty=K/(\gamma+R)$ slowly. Since $\varphi=0.95$ at $u=0.188$, the width reaches $0.95\,W_\infty$
at $h=0.95\,W_\infty/0.188=5.05\,W_\infty$.

\section*{Note S2: The insertion point and the glide criterion}

We insert the dislocation by removing one period of the upper half-crystal at $x_0$ and straining the upper half over
a 100\,\AA{} wide window around $x_0$. The Monte Carlo configuration remains in registry across the glide plane outside the core.
The perfect dislocation then dissociates symmetrically. The leading partial moves into the ordered crystal, and
the trailing partial moves backwards, producing a stacking fault in material whose chemistry remains in registry
across the plane. When the trailing partial moves forwards over this region, it removes the fault it created,
recovering $\gamma$ without incurring $\gchem$. Beyond $x_0$, it shears pristine order at an energy cost of
$\gchem-\gamma$. In every run, the trailing partial first reaches $x_0$. The fault drives this motion when $\gamma>0$,
while $\gamma<0$ requires an applied force, as in s500 and s2000. We determine the threshold from its motion
afterwards (Fig.~\ref{fig:traj}). Near threshold, a strong obstacle arrests it 7--53\,\AA{} beyond $x_0$.

\textit{The periodic image of the leading partial.} In a cell periodic along $x$ the trailing partial has the leading
partial ahead of it at the distance $W$ and the leading partial's periodic image behind it at the gap $L_x-W$. Both
repel it. At $W=L_x/2$, the two forces cancel. For $W>L_x/2$, the image exerts the stronger force and drives
the trailing partial forwards. Without a barrier, three Langevin seeds of s4000 at
0.53\,GPa in the 160\,nm cell leave the same parking position when the gap falls to 330--370\,\AA, within 13\,ps of
each other, and with 4\,ps damping it leaves at 460--520\,\AA{} (Fig.~\ref{fig:image}a). The stress on the parked trailing partial was measured from the per-atom virial
of the atoms within 15\,\AA{} of the glide plane, in 20\,\AA{} bins every 0.1\,ps, interpolated to 50, 70 and 90\,\AA{}
on both sides of the partial, where its own antisymmetric field cancels, and combined as
$\sigma_{xz}+\sigma_{yz}\tan30^\circ$, the glide force per edge component $b/2$ of a 30$^\circ$ partial. Averaged over
all bins it equals the slab stress. It rises as the leading partial approaches, by 0.02--0.03\,GPa at a gap of 500\,\AA{}
and by 0.05--0.09\,GPa between 400 and 170\,\AA, in all four runs (Fig.~\ref{fig:image}b). This push lowers the
threshold: when the stress is raised with the leading partial stopped at a gap of 270\,\AA, the trailing partial leaves
the same obstacle 0.03\,GPa earlier than at a gap of 816\,\AA, half a cell, where the two pushes cancel
(Fig.~\ref{fig:image}c).

We therefore stop the leading partial at a band of fixed atoms half a cell ahead of the trailing partial for the whole
run, and use runs without the band only up to $W=L_x/2$ (Methods; Table~\ref{tab:runs}). The two cell lengths place $x_0$ in different chemical environments on the same glide plane, leading to
different stopping positions and thresholds. Thicker slabs and longer lines give the same decoupled glide
(Fig.~\ref{fig:controls}).

\section*{Note S3: The two channels, their calibration and the local test}

The per-atom stress is $\sigma^{(a)}=S^{(a)}/\Omega$, with $S^{(a)}$ the per-atom virial and $\Omega$ the atomic volume, and
both maps are smoothed as in Eq.~(8) of the main text. The strength of Eq.~(9) reaches a plateau from $L\approx40$\,\AA; we
quote it at $L=80$\,\AA.

The local fault-energy maps depend on the coarse-graining length. When the translation has a component along
$x$, the distribution of its energy among atoms introduces noise along $x$ that persists after averaging along the line. At
$s=3$\,\AA{} the strength of the leading partial's fault channel is $76\times10^3$\,mJ$^2$\,m$^{-4}$\,\AA{} in s0, against 18
for a translation along the line only, and the two agree within a factor of 1.5 at $s=9$\,\AA. We therefore compare the
channels at $s=6$ and 9\,\AA, where the conclusions are the same. On the same plane and chemistry, the correlation between
the fault map and the stress channel of the same partial is 0.1--0.43 for the leading partial, rising with order (slope
0.25--0.6), about 0.1 for the trailing partial, and $-0.05$ to $-0.2$ in the random and Ni-rich alloys, at zero lag where it
exists. A first-order term of one expansion would give a slope of 1.

\textit{Calibration.} Each channel is calibrated on the force that holds the trailing partial in sustained glide in
s2000--s37000, the centre and half-width of each bracket, fitted as $f=A\,(L\,{\rm Var})^n$ to the strength of the trailing
partial's channel by weighted least squares on the logarithms (Fig.~\ref{fig:channels}a--c). The exponent is 0.72 for the
stress field, 0.71 for the fault energy and 0.71 for their sum. Both channels strengthen along this series, so the three fits describe the data equally well. In a leave-one-out
test, each fit recovers s4000 and s8000 within their brackets. For s37000, which lies beyond the range of the other
states, the fits overestimate the pinning force at 46--50 compared with the measured 32--40\,mJ\,m$^{-2}$. Applied to the strengths of the leading partials, the fits give the predictions of
Fig.~4c of the main text. The stress channels of the leading partials of Ni80s30000 and Ni70s30000,
11.6 and $17.3\times10^3$\,mJ$^2$\,m$^{-4}$\,\AA, lie within or just above the calibrated range of 5.0--16.2, so the
stress-only prediction that fails is an interpolation. Their fault channels, 3.7 and 8.1, lie below the calibrated range of
20--63, as do the stress channels of random Ni80 and Ni70, so those predictions are extrapolations.

\textit{Local test.} We sample the bare field at the positions of each partial. The dislocation cells and the
defect-free crystals share the chemistry atom by atom (the same type for 99.9--100\% of the atoms in the two layers at the
glide plane, mean position offsets 0.03--0.11\,\AA). For each of the 46 rows along the line we took how far the partial sticks
out from its mean position (40\,ps mean profile) and the outward push of the field at its position,
$-b_y\bar\sigma_{yz}\pm(b/2)\bar\sigma_{xz}$ ($s=3$\,\AA), and correlated the two over the rows of both partials. In all six
runs of s4000 and s8000, at three slab thicknesses, the correlation is 0.16--0.37, against a null spread of 0.11--0.13 (one
standard deviation) from the same field shifted to unrelated chemistry, by 5--41 rows along the line and 20--60\,\AA{} along
$x$ (300 shifts; Fig.~\ref{fig:channels}d). The random alloys were not tested; the defect-free and dislocation cells of Ni70
carry different chemistry (type match 0.53).

\section*{Note S4: The lone leading partial and its retreat}

With the trailing partial stopped by a band of fixed atoms just ahead of it, the leading partial alone is driven by
$\tau b/2+\Fslab(W)-\gamma-R$. At constant stress it advances until an obstacle holds it, with a forward pinning force
$f_{\rm fw}\ge\tau b/2+\Fslab-\gamma-R$, and at a higher stress it passes the same site. Lowering the stress on the stalled
partial makes it retreat once $\gamma+R-\tau b/2-\Fslab$ exceeds the backward pinning $f_{\rm bw}$ of the site. With
$\tau_{\rm f}$ bracketed by the stress at which the partial stalled at the site and the lowest stress that passed it, and
$\tau_{\rm b}$ by the highest stress at which it retreats and the lowest at which it holds,
\begin{equation}
\frac{(\tau_{\rm f}^{\rm lo}-\tau_{\rm b}^{\rm hi})\,b}{4}\le\frac{f_{\rm fw}+f_{\rm bw}}{2}
\le\frac{(\tau_{\rm f}^{\rm hi}-\tau_{\rm b}^{\rm lo})\,b}{4},
\end{equation}
because $\gamma$, $R$ and $\Fslab$ are the same at a given site and cancel from the difference. The hysteresis
is independent of $R$ and applies to both equal and unequal pinning forces. If $f_{\rm fw}=f_{\rm bw}$, the
difference of the two balances gives $R=(\tau_{\rm f}+\tau_{\rm b})b/4+\Fslab-\gamma$. For unequal pinning forces,
this expression gives $R+(f_{\rm fw}-f_{\rm bw})/2$.

Table~\ref{tab:lone} gives the thresholds and forces from the 43 runs. The trailing partial stayed
behind the band in all of them. Each retreat series in the four Ni-rich alloys shows a clear threshold. Below it, the partial retreats by
30--132\,\AA. Just above it, the partial remains within 10\,\AA{} of its starting position. At the highest
stresses in Ni70 and Ni80, close to the forward threshold, it advances. The hysteresis is the same with and without SRO,
7--14 against 7--12\,mJ\,m$^{-2}$ for Ni70 and 5--10 against 4--8\,mJ\,m$^{-2}$ for Ni80. In s8000, the control, the
partial retreated at every stress tried, by 63--325\,\AA{} from 0.12 down to $-0.06$\,GPa, whereas $f_{\rm fw}=f_{\rm bw}$
with $R=5.3$ or its own $R=9.0$\,mJ\,m$^{-2}$ predicts that it holds down to 0.00 or 0.05\,GPa. With $f_{\rm fw}=f_{\rm bw}$,
s8000 needs $R\ge10.7$\,mJ\,m$^{-2}$; with $R=5.3$\,mJ\,m$^{-2}$ it needs $f_{\rm bw}\le12.8$ against $f_{\rm fw}\ge23.6$\,mJ\,m$^{-2}$.
We did not test which applies, and since the same may hold to a lesser degree in the Ni-rich alloys, their values of $R$
(brackets between $-1$ and 10\,mJ\,m$^{-2}$, each consistent with $5.3\pm4.7$) do not fix $R$ state by state; the main text keeps $R=5.3\pm4.7$\,mJ\,m$^{-2}$.

The thresholds apply over the time window of the simulations. Two of the forward stalls that bound $\tau_{\rm f}$ from below
ended later: in Ni70 at 0.32\,GPa the partial stalled for 400\,ps and left at 600\,ps, and in Ni80 at 0.45\,GPa, continued at
the same stress in the retreat series, it stayed for more than 500\,ps in all and then advanced by 33\,\AA{}.

\textit{Stalled lines.} The 11 stalls in Fig.~4d of the main text are from s8000, Ni80, Ni70s30000 and
Ni80s30000. We exclude Ni70 because its defect-free and dislocation cells have different chemical configurations
(Note~S3). At $s=9$\,\AA{}
the combined $z$ of the fault-energy and stress maps are $-3.3$ and $-3.3$, against $-2.7$ and $-3.7$ at $s=6$\,\AA; both are
upper bounds in significance, because the stalls of one state share chemistry. At the highest stress at which Ni70s30000
stalls, the stress field resists ($-13$ and $-15$\,mJ\,m$^{-2}$) and the fault energy does not ($+0.3$ and $+4$\,mJ\,m$^{-2}$).
For the six stalls at $W>120$\,\AA, where $\Fslab$ is smallest, the mean force left over falls from 13.5\,mJ\,m$^{-2}$
without the channels to 9.3 (fault energy), 7.5 (stress) and 3.2\,mJ\,m$^{-2}$ (both). The scatter across stalls remains 9\,mJ\,m$^{-2}$ when either channel is included.

\clearpage
\begin{table*}[h]
\caption{\textbf{Alloy states and their planar energies and rest widths.} The table lists the sampling step in the 300\,K hybrid MD/MC run, the first-shell order $\Sigma|\alpha^{(1)}_{ij}|$, the stacking-fault energy $\gamma_U$ at 300\,K and the chemical energy $\gchem$. The margin $\gchem-2(\gamma_U+R)$ uses $R=5.3$\,mJ\,m$^{-2}$ and predicts decoupling when positive. The rest width $W$ is measured in the thin slab on glide plane r0 at 300\,K. The corresponding residual is $R=\Fslab(W)-\gamma_U$. Energies and forces are in mJ\,m$^{-2}$, and widths are in \AA.}
\label{tab:alloys}
\begin{ruledtabular}
\begin{tabular}{llrrrrrrrl}
State & Composition & Step & $\Sigma|\alpha^{(1)}_{ij}|$ & $\gamma_U$ & $\gchem$ & Margin & $W$ & $R$ & Branch \\
\hline
s500 & CrCoNi & 500 & 0.53 & $-$23.2 & 31.0 & 66.9 & 198.0 & 23.1 & decoupled \\
s1000 & CrCoNi & 1000 & 0.84 & $-$12.5 & 47.2 & 61.7 & 114.4 & 19.0 & decoupled \\
s2000 & CrCoNi & 2000 & 1.18 & $-$0.7 & 63.0 & 53.8 & 102.2 & 10.1 & decoupled \\
s3000 & CrCoNi & 3000 & 1.37 & 5.8 & 71.0 & 48.7 & 86.7 & 8.8 & decoupled \\
s4000 & CrCoNi & 4000 & 1.49 & 10.5 & 77.4 & 45.9 & 81.4 & 6.6 & decoupled \\
s8000 & CrCoNi & 8000 & 1.74 & 22.0 & 90.6 & 36.0 & 60.3 & 9.0 & decoupled \\
s16000 & CrCoNi & 16000 & 1.91 & 33.0 & 103.0 & 26.3 & 47.9 & 11.8 & decoupled \\
s37000 & CrCoNi & 37000 & 2.02 & 46.1 & 116.5 & 13.8 & 47.5 & $-$0.6 & decoupled \\
Ni70s30000 & Cr$_{15}$Co$_{15}$Ni$_{70}$ & 30000 & 3.16 & 54.5 & 45.2 & $-$74.5 & 44.4 & $-$4.4 & coupled \\
Ni80s30000 & Cr$_{10}$Co$_{10}$Ni$_{80}$ & 30000 & 2.53 & 68.6 & 27.4 & $-$120.4 & 34.0 & 2.5 & coupled \\
Ni60 & Cr$_{20}$Co$_{20}$Ni$_{60}$ & -- & 0.00 & 4.9 & 0.0 & $-$20.4 & 101.0 & 4.4 & coupled \\
Ni65 & Cr$_{17.5}$Co$_{17.5}$Ni$_{65}$ & -- & 0.00 & 16.0 & 0.0 & $-$42.7 & 71.3 & 6.3 & coupled \\
Ni70 & Cr$_{15}$Co$_{15}$Ni$_{70}$ & -- & 0.00 & 27.3 & 0.0 & $-$65.1 & 55.7 & 8.0 & coupled \\
Ni80 & Cr$_{10}$Co$_{10}$Ni$_{80}$ & -- & 0.00 & 51.2 & 0.0 & $-$113.1 & 40.0 & 6.2 & coupled \\
\end{tabular}
\end{ruledtabular}
\end{table*}

\begin{table*}[h]
\caption{\textbf{Glide thresholds under constant stress at 300\,K in the thin slab.} Each entry gives the highest stress at which the partial or the pair stays and the lowest at which it moves, in GPa; $\le$ marks a one-sided bound. In the equiatomic states, the trailing partial leaves $x_0$ when it passes $x_0+60$\,\AA{} and glides on when it passes $x_0+300$\,\AA, which is judged in the 160\,nm cell only. The bounds come from runs with the leading partial stopped at the band and from runs without it while $W\le L_x/2$ (Methods); Supplementary Fig.~\ref{fig:traj} shows these runs. In the other states the pair glides as a whole, and the bounds refer to its centre passing $x_0$.}
\label{tab:runs}
\begin{ruledtabular}
\begin{tabular}{llcc}
State & Cell & Trailing partial leaves $x_0$ & Trailing partial glides past $x_0+300$\,\AA \\
\hline
s500 & 80 nm & 0.37--0.43 & -- \\
s500 & 160 nm & 0.41--0.45 & 0.41--0.45 \\
s2000 & 80 nm & 0.47--0.52 & -- \\
s2000 & 160 nm & 0.47--0.52 & 0.56--0.61 \\
s4000 & 80 nm & 0.54--0.59 & -- \\
s4000 & 160 nm & 0.54--0.58 & 0.63--0.66 \\
s8000 & 80 nm & 0.56--0.59 & -- \\
s8000 & 160 nm & 0.56--0.60 & 0.65--0.70 \\
s16000 & 80 nm & 0.60--0.61 & -- \\
s16000 & 160 nm & 0.62--0.67 & 0.73--0.78 \\
s37000 & 80 nm & 0.64--0.71 & -- \\
s37000 & 160 nm & 0.66--0.71 & 0.78--0.84 \\
\hline
 & & \multicolumn{2}{c}{Pair glides past $x_0$} \\
\hline
Ni80s30000 & 80 nm & \multicolumn{2}{c}{0.13--0.18} \\
Ni70s30000 & 80 nm & \multicolumn{2}{c}{0.24--0.29} \\
Ni80 & 80 nm & \multicolumn{2}{c}{$\le$0.09} \\
Ni70 & 80 nm & \multicolumn{2}{c}{0.05--0.09} \\
\end{tabular}
\end{ruledtabular}
\end{table*}

\begin{table*}[h]
\caption{\textbf{Thresholds and pinning forces of the lone leading partial.} The trailing partial is stopped by a band of fixed atoms just ahead of it (80\,nm thin slab, 300\,K). The forward threshold $\tau_{\rm f}$ lies between the stress at which the leading partial stalled at the restart site and the lowest stress that passed it; the backward threshold $\tau_{\rm b}$ lies between the highest stress at which it retreats from that site and the lowest at which it holds (Methods, Note~S4). The mean pinning force $(f_{\rm fw}+f_{\rm bw})/2=(\tau_{\rm f}-\tau_{\rm b})b/4$ does not depend on $R$, and the same thresholds give $R$ if $f_{\rm fw}=f_{\rm bw}$. The forward pinning force $f_{\rm fw}$ is bracketed by all forward runs with $R=5.3$\,mJ\,m$^{-2}$. Stresses are in GPa and forces in mJ\,m$^{-2}$.}
\label{tab:lone}
\begin{ruledtabular}
\begin{tabular}{lccccc}
State & Forward & Backward & Mean pinning & $R$ if & Forward pinning \\
 & threshold $\tau_{\rm f}$ & threshold $\tau_{\rm b}$ & $(f_{\rm fw}+f_{\rm bw})/2$ & $f_{\rm fw}=f_{\rm bw}$ & $f_{\rm fw}$ at $R=5.3$ \\
\hline
s8000 & 0.41--0.48 & $>$0.12 & $\le$22.8 & $\ge$10.7 & 23.6--33.1 \\
Ni70 & 0.32--0.37 & 0.17--0.22 & 6.7--12.5 & 2.7--8.6 & 7.2--13.6 \\
Ni70s30000 & 0.55--0.60 & 0.38--0.44 & 6.7--13.8 & 3.3--10.4 & 9.3--15.7 \\
Ni80 & 0.45--0.49 & 0.35--0.39 & 3.6--8.3 & $-$1.1--3.7 & $-$0.4--4.4 \\
Ni80s30000 & 0.62--0.66 & 0.50--0.54 & 4.8--10.1 & 1.6--6.9 & 3.5--9.0 \\
\end{tabular}
\end{ruledtabular}
\end{table*}

\clearpage
\begin{figure*}[p]
\centering
\figfile{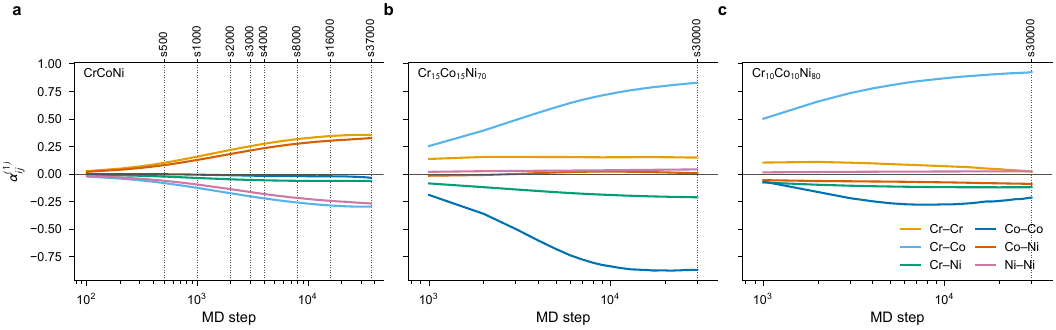}
\caption{\textbf{Evolution of first-shell chemical short-range order.}
Warren--Cowley parameters $\alpha^{(1)}_{ij}=1-P_{ij}/c_j$ for the six distinct species pairs in \textbf{a} equiatomic
CrCoNi, \textbf{b} Cr$_{15}$Co$_{15}$Ni$_{70}$ and \textbf{c} Cr$_{10}$Co$_{10}$Ni$_{80}$. Here $P_{ij}$ is the
probability that a first neighbour of species $i$ is of species $j$, and $c_j$ is the atomic fraction of species $j$.
Relative to random mixing, positive values indicate avoidance and negative values indicate preference. The hybrid runs
used 6.6-million-atom cells at 300\,K, with one Monte Carlo cycle every 100 MD steps. The early trajectory in panel
\textbf{a} includes data from a repeat run with more frequent snapshots. Dotted lines mark the sampled states listed in
Table~\ref{tab:alloys}.}
\label{fig:wc}
\end{figure*}

\begin{figure*}[p]
\centering
\figfile{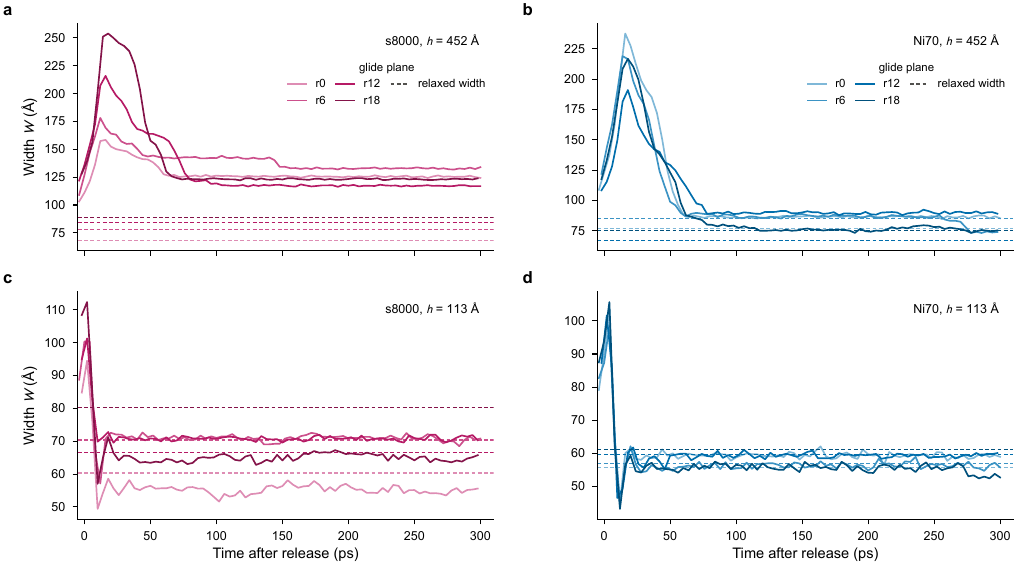}
\caption{\textbf{Ribbon width after release of the Escaig stress.} The stress is removed at $t=0$. Traces are shown
for four glide planes in s8000 (\textbf{a}, \textbf{c}) and Ni70 (\textbf{b}, \textbf{d}), in the thick slab
(\textbf{a}, \textbf{b}, $h=452$\,\AA) and the thin slab (\textbf{c}, \textbf{d}, $h=113$\,\AA). The plane r0 is the central glide plane, and r6, r12 and r18 lie 6, 12 and 18
\{111\} layers away from it. The relaxed width of each plane is $W_{\rm lo}$, approached from below, and the width at the end
of each trace is $W_{\rm hi}$, approached from above (Eq.~(6) of the main text).}
\label{fig:release}
\end{figure*}

\begin{figure*}[p]
\centering
\figfile{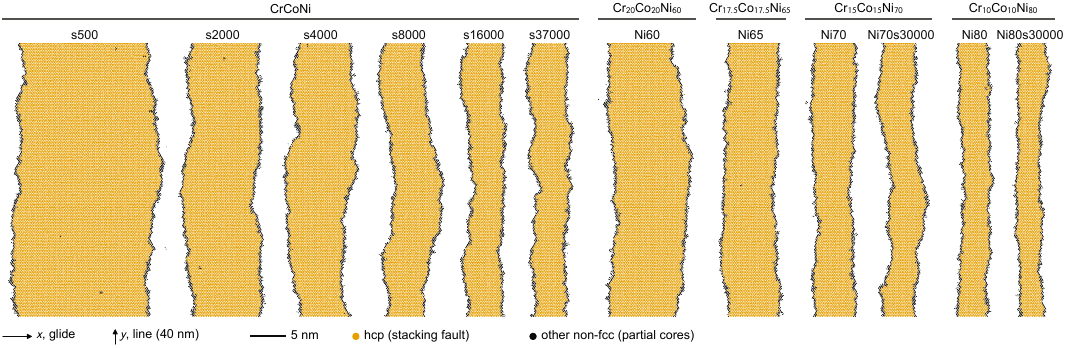}
\caption{\textbf{Relaxed dissociated edge dislocations at 300\,K.} Top views of the glide plane in the thin slab.
Each panel shows 40\,nm along the dislocation line, with the same scale for all ribbons. The views include
atoms within 12\,\AA{} of the glide plane. The hcp atoms mark the stacking fault, and the other non-fcc
atoms mark the partial cores.}
\label{fig:ribbons}
\end{figure*}

\begin{figure*}[p]
\centering
\figfile{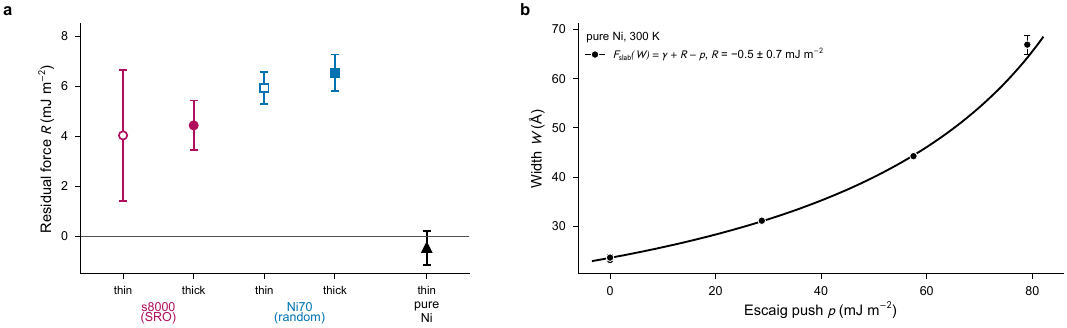}
\caption{\textbf{Residual force across glide planes and in pure Ni.}
\textbf{a} For s8000 and Ni70, $R$ is averaged over four glide planes in each of the thin and thick slabs.
For pure Ni in the thin slab, $R$ is the mean of $\Fslab(W)+p-\gamma$ over the five constant-stress measurements
in \textbf{b}. Error bars show the standard error of each mean.
\textbf{b} Width of the dissociated edge dislocation in pure Ni at 300\,K as a function of the Escaig force $p$
on each partial. Positive $p$ drives the partials apart. The simulation uses the same thin slab geometry and width
measurement procedure as for the alloys. Each width is averaged over the final 20\,ps at constant stress.
Error bars show standard errors computed from 4\,ps block averages. The curve solves $\Fslab(W)=\gamma+R-p$ using the mean $R$.}
\label{fig:residual}
\end{figure*}

\begin{figure*}[p]
\centering
\figfile{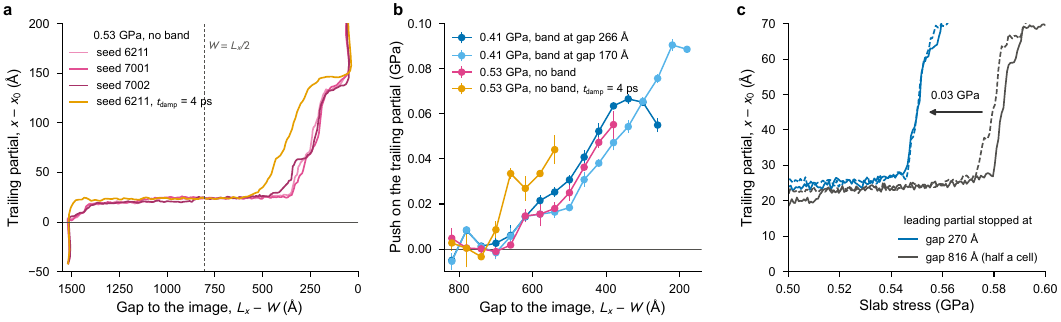}
\caption{\textbf{Effect of the leading partial's periodic image on the trailing partial} (s4000, $L_x=160$\,nm, thin slab,
300\,K). \textbf{a} Position of the trailing partial relative to $x_0$ at 0.53\,GPa without a band, against the gap
$L_x-W$ between the image of the leading partial and the trailing partial. Time increases to the right. Three seeds use
1\,ps Langevin damping and one run 4\,ps. \textbf{b} Push on the parked trailing partial while the leading partial
approaches, measured with a stress probe as $\sigma_{xz}+\sigma_{yz}\tan30^\circ$ minus the slab stress and taken relative
to its value at gaps of 740--880\,\AA, in four runs. Error bars give the s.e.m. over blocks. \textbf{c} Trailing partial
against the slab stress, raised at 0.35\,GPa\,ns$^{-1}$, with the leading partial stopped by a band at a gap of
270\,\AA{} or of 816\,\AA{} (half a cell), where the leading partial and its image push equally and cancel. Solid and dashed lines are two seeds. The trailing
partial leaves its obstacle at $x_0+23$\,\AA{} at a stress 0.03\,GPa lower at the gap of 270\,\AA.}
\label{fig:image}
\end{figure*}

\begin{figure*}[p]
\centering
\figfile{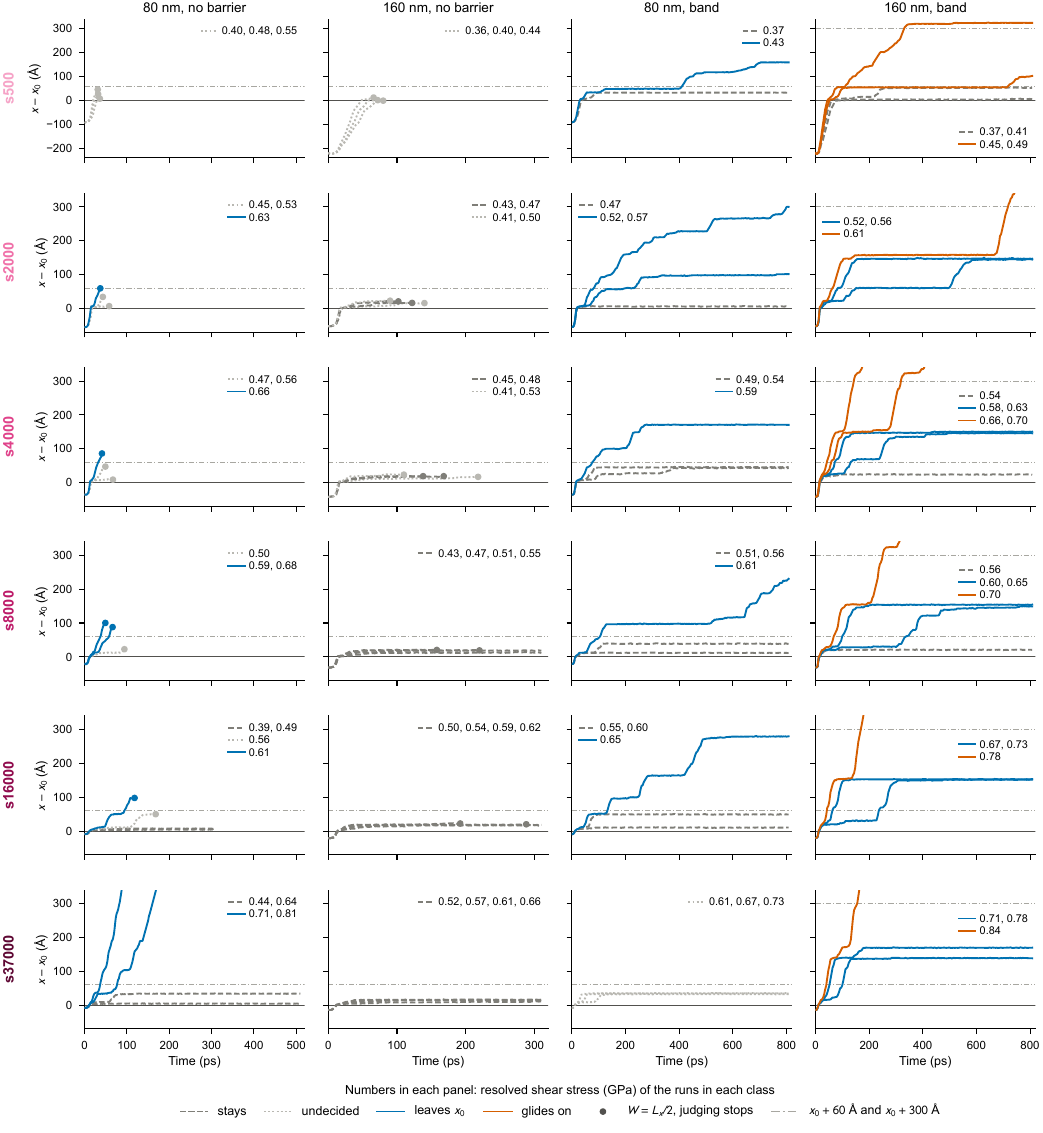}
\caption{\textbf{Trailing-partial trajectories under constant stress.} Positions for all equiatomic SRO states are
averaged along the line and shown relative to the insertion point $x_0$. The columns group runs by whether
a band of fixed atoms half a cell ahead stops the leading partial, and by cell length (80 and 160\,nm).
Colour and line style give the class of each run, and the numbers in each panel give the measured stresses (GPa) of
the runs in each class, so the brackets of the thresholds can be read off directly (Table~\ref{tab:runs}). Runs without a
barrier are drawn only while $W\le L_x/2$, because beyond that the periodic image of the leading partial pushes the
trailing partial (Note~S2); dots mark where $W$ reaches $L_x/2$. Runs below 0.35\,GPa, far below every threshold, are
not drawn. In s37000 in the 80\,nm cell with the band, the leading partial stops short of the band, so these
runs give no bound and are drawn as undecided.}
\label{fig:traj}
\end{figure*}

\begin{figure*}[p]
\centering
\figfile{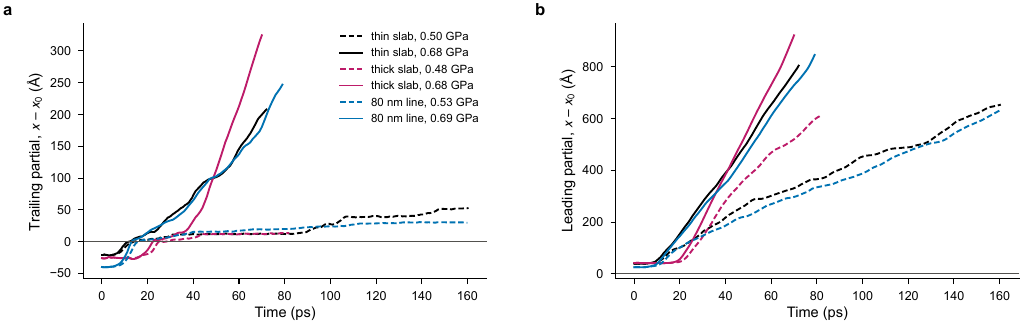}
\caption{\textbf{Decoupled glide at different slab thicknesses and line lengths.}
Positions of the \textbf{a} trailing and \textbf{b} leading partials of s8000 relative to $x_0$.
The configurations are the thin slab ($h=113$\,\AA), a slab four times thicker with the same glide-plane
chemistry ($h=452$\,\AA) and a dislocation line 80\,nm long. Each configuration is tested at a low and a high stress.}
\label{fig:controls}
\end{figure*}

\begin{figure*}[p]
\centering
\figfile{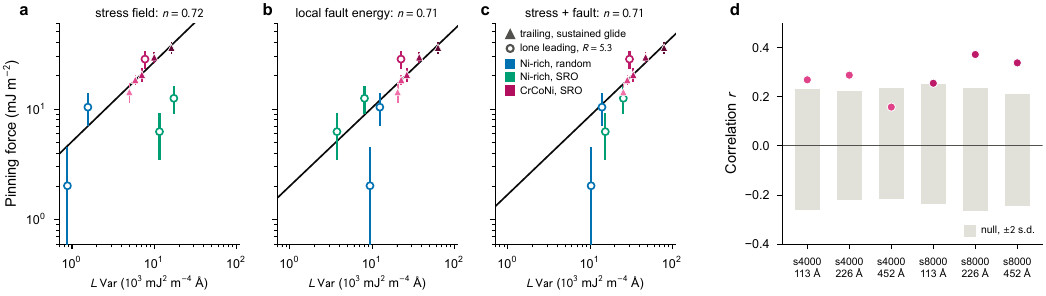}
\caption{\textbf{Calibration of the two pinning channels and local forces on the pinned line.}
\textbf{a--c} Pinning force inferred from the sustained-glide threshold of the trailing partial in s2000--s37000 (triangles, centre and half-width of each bracket) against the strength
$L\,{\rm Var}$ ($s=6$\,\AA, $L=80$\,\AA) of the trailing partial's stress channel (\textbf{a}), fault channel (\textbf{b}) and
their sum (\textbf{c}), with the power-law fit as a line. The colours mark the alloy families. The open circles are the lone leading partials of the main text,
forward force with $R=5.3$\,mJ\,m$^{-2}$, at the strength of their own channel, so that a circle on the line agrees with the
prediction of that channel. \textbf{d} Correlation between the local displacement of each partial from its mean line position and the outward force
of the bare field of the same chemical configuration at that position, for s4000 and s8000 at three slab thicknesses. The null
distribution comes from 300 shifts of the field onto unrelated chemistry.}
\label{fig:channels}
\end{figure*}

\clearpage
\bibliographystyle{naturemag}
\bibliography{refs}